\documentclass[11pt]{article}
\usepackage[T1]{fontenc}
\usepackage[utf8]{inputenc}
\usepackage{mathptmx}
\usepackage{courier}
\usepackage[margin=1in]{geometry}
\usepackage{graphicx,booktabs,amsmath,amssymb,array}
\usepackage[numbers,sort&compress]{natbib}
\usepackage[hidelinks]{hyperref}
\usepackage{caption}
\graphicspath{{figs/}}

\hypersetup{pdftitle={Testing periodic-orbit theory on a chaotic baroclinic wave},
  pdfauthor={Nicholas B. Tufillaro}}

\title{Testing periodic-orbit theory on a chaotic baroclinic wave}
\author{Nicholas B. Tufillaro\\ \small Aqualytics, Corvallis, Oregon\\ \small \texttt{nick@aqualytics.eco}}
\date{\small December 2026}

\begin{document}
\maketitle

\begin{abstract}
\noindent
I test the periodic-orbit theory of chaos on a geophysical flow of moderate dimension, the weakly
nonlinear baroclinic wave of Pedlosky in the eight-dimensional form studied by Samelson. Its chaotic
attractor is thin, and its return map is nearly, but not quite, one-dimensional. Starting Newton's method from points of the attractor, I find 15\,138 prime periodic orbits through period 26, which appear to be all there are, and use them to test the symbolic dynamics, the template, the topological entropy and the cycle expansions
against one another and against long trajectories. The partition through the homoclinic tangencies
names every orbit correctly. From period 9 on, however, the one-dimensional map allows orbits that the
flow does not have. Cycle expansions recover smooth averages to a few parts in $10^5$. They
recover the Lyapunov exponent only to one or two per cent until long, weakly unstable orbits near the fold
are added. A comparison of the thickness of the attractor with the spacings of the orbits shows how
far each low-dimensional description reaches.
\end{abstract}

\section{Introduction}

The unstable periodic orbits of a chaotic attractor carry most of what is known about it. Their symbolic names give the grammar of the dynamics and the topological entropy. Their knots and links, organized by a branched manifold or template, give a topological classification of the flow
\cite{Mindlin1990,Tufillaro1992,BirmanWilliams1983}; and their multipliers, combined in cycle
expansions of zeta functions, give averages over the natural measure such as the Lyapunov exponent
\cite{Artuso1990a,Artuso1990b,ChaosBook}. Each of these tools was developed and tested on maps of the
plane and on flows in three dimensions, such as the H\'enon map, the R\"ossler and Lorenz equations, and
a number of lasers and chemical oscillators. Cvitanovi\'c, Gunaratne and Procaccia \cite{Cvitanovic1988} introduced the pruning front for H\'enon-type maps, and Fang
\cite{Fang1995} measured how far a one-dimensional grammar holds in such maps and flows.

Geophysical models have seldom been treated this way. Kazantsev \cite{Kazantsev1998} computed periodic
orbits of a barotropic ocean model, and Samelson \cite{Samelson2001a,Samelson2001b} found 157 unstable
periodic orbits through period 15 in the weakly nonlinear baroclinic-wave model of Pedlosky
\cite{Pedlosky1971,PedloskyFrenzen1980}. He used them to study the growth of small disturbances, with
the cycle-expansion papers of Artuso, Aurell and Cvitanovi\'c \cite{Artuso1990a,Artuso1990b} as his
motivation, but he did not compute a zeta function. His model is a good test of the theory. It is an
asymptotic reduction of the quasigeostrophic equations near the threshold of baroclinic instability, so
each of its eight variables has a physical meaning. Its attractor is thin and its return map nearly
one-dimensional, but the flow is neither uniformly hyperbolic nor of finite grammar.

In this paper I carry the periodic-orbit program through on Samelson's model and test each part against
the others and against long trajectories. The methods are known; what the model adds is a case in
which every number can be checked. I find 15\,138 prime orbits through period 26, which appear to be all there are, by starting multiple-shooting Newton iterations on the attractor itself, and a further 13\,448 orbits of periods 27
to 43 by a search ordered by stability. With them I show that the partition through the homoclinic tangencies gives every orbit the name it has on the one-dimensional map. I also show that the grammar of the one-dimensional map fails from period 9, and that the topological zeta
function of the orbits has coefficients that no unimodal map can produce. The cycle expansions give
the escape rate and the smooth averages quickly and the Lyapunov exponent slowly. I trace the slow
convergence to measure missing next to the critical point, carried by long and weakly unstable orbits,
and recover the exponent to half a per cent by adding those orbits and ordering the expansion by
stability. Comparing the thickness of the attractor with spacings measured on the orbits shows that the template holds through period 5 and fails from about period 7, the one-dimensional map supplies distinct orbits to about period
10, and the symbolic names hold through period 26 at least. Finally I ask what dynamical noise does to
each of these.

This paper is organized as follows. Section~\ref{sec:model} gives the model and its return map, and
Sect.~\ref{sec:orbits} the search for the periodic orbits. Section~\ref{sec:symbolic} treats the
symbolic dynamics, Sect.~\ref{sec:template} the template and braids, and Sect.~\ref{sec:entropy} the
topological entropy. Section~\ref{sec:cycle} gives the cycle expansions and the repair of the Lyapunov
exponent. Section~\ref{sec:reach} measures how far each description reaches, and
Sect.~\ref{sec:noise} adds noise. Section~\ref{sec:discussion} discusses where cycle expansions work and
fail and what further tests the model allows. The appendix describes the code and data.

\section{The model and its return map}
\label{sec:model}

\subsection{The wave--mean equations}

The model describes a two-layer fluid on a rotating plane in a periodic channel, with a rigid lid, a
basic flow whose speed differs between the layers, and Ekman friction at top and bottom
\cite{Phillips1954,Pedlosky1987}. Just above the threshold of baroclinic instability a single wave grows
on the vertical shear and, as it grows, reduces the shear that feeds it. Pedlosky \cite{Pedlosky1971}
derived the weakly nonlinear equations for the wave and the correction it makes to the zonal flow, and
Pedlosky and Frenzen \cite{PedloskyFrenzen1980} found that their solutions pass through a sequence of
period doublings to chaos as the friction is varied. Klein and Pedlosky \cite{KleinPedlosky1986}
followed the instability further from threshold.

In Samelson's notation \cite{Samelson2001a} the state is $x = (A, B, V_1, \ldots, V_J)$. Here $A$ is
the scaled amplitude of the wave, $B$ measures the phase shift of the wave between the two layers, and
$V_j$ is a scaled combination of the $j$th mode of the correction to the zonal flow and the squared
amplitude of the wave. The equations are
\begin{align}
\dot A &= -\gamma A + B, \label{eq:A}\\
\dot B &= -\tfrac{1}{2}\gamma B + A\Big(1 + \tfrac{1}{2}\gamma^2 - \sum_{j=1}^{J} a_j\,(A^2 + V_j)\Big), \label{eq:B}\\
\dot V_j &= -\gamma\,(b_j V_j - c_j A^2), \qquad j = 1, \ldots, J, \label{eq:V}
\end{align}
with coefficients
\begin{equation}
a_j = \frac{32 m^2 q_j}{(q_j - 4m^2)^2 (q_j \pi^2 + K^2)}, \qquad
b_j = \frac{q_j \pi^2}{q_j \pi^2 + K^2}, \qquad c_j = 2 - b_j, \qquad q_j = (2j - 1)^2 .
\label{eq:coef}
\end{equation}
The parameter $\gamma$ is the Ekman friction divided by twice the growth rate of the linear wave, $K$ is
the total wavenumber of the wave, and $m$ is its cross-channel mode number. In Eq.~(\ref{eq:B}) the term
$A(1 + \gamma^2/2)$ is the linear instability, and the sum is the saturation of the wave by the change
it makes in the mean flow. Equation~(\ref{eq:V}) says that each mode of the mean flow is driven by the
square of the wave amplitude and relaxed by friction. With $\gamma = 0$ the $V_j$ are constants and
Eqs.~(\ref{eq:A}) and (\ref{eq:B}) reduce to an integrable cubic oscillator of the Duffing type. I follow
Samelson and take $m = 1$, $K^2 = 2\pi^2$ and $J = 6$, which gives the flow eight dimensions, and
$\gamma = 0.1315$, where the flow is chaotic.

Two properties of the equations are used below. First, they are unchanged by $(A, B) \to (-A, -B)$,
a shift of the wave by half a wavelength along the channel. At $\gamma = 0.1315$ the attractor studied
here is one of a pair of mirror images, and Samelson's calculations suggest that the pair merges near
$\gamma = 0.1316$ \cite{Samelson2001a}. I work with one of the pair. Second, the divergence of the flow is
constant,
\begin{equation}
\nabla\cdot v = -\gamma\Big(\tfrac{3}{2} + \sum_{j=1}^{J} b_j\Big) = -0.854470 ,
\label{eq:div}
\end{equation}
so every volume in state space shrinks by the factor $e^{-0.8545\,t}$, whatever the state. For a
periodic orbit of period $T_p$ this fixes the product of its Floquet multipliers.

The attractor is not the only one. At $\gamma = 0.1315$ the steady finite-amplitude wave ($A = 1$,
$B = \gamma$, $V_j = c_j A^2/b_j$) is weakly stable, and there is a second irregular attractor with
$A \approx 1.64$ on the section defined below. A trajectory started near the origin at $\gamma = 0.1315$
falls onto that second attractor. I reach Samelson's attractor by starting near the origin at
$\gamma = 0.1280$, where the attractor is a stable limit cycle, and following it up in $\gamma$ through
the period doublings, which is presumably what the bifurcation diagram of Ref.~\cite{Samelson2001a} did.

\subsection{Section and return map}

The wave amplitude oscillates between a positive and a negative maximum. Samelson's section catches
each positive maximum; I take the crossings $\mathcal{P} = \{B = 0,\ A > 0,\ \dot B < 0\}$, which come
just after the maximum of $A$ since $\dot A = -\gamma A$ on the section. On it the state is the
7-vector $(A, V_1, \ldots, V_6)$, and the return map $P$ carries one positive maximum to the next, a time
of about 24.4. I integrate Eqs.~(\ref{eq:A})--(\ref{eq:V}) by fixed-step fourth-order Runge--Kutta
($\Delta t = 0.02$) together with the variational equations, and land on the section with one
Runge--Kutta step in $B$ as the independent variable \cite{Henon1982}. The $7\times7$ Jacobian matrix of
$P$ is then the exact Jacobian of the discrete map. Every number I could check against Samelson's papers agrees to within one in the last digit printed there (Table~\ref{tab:checks}), apart from the range of $A$, which he gives only through his figure axes, and the Lyapunov exponent, which comes out five per cent larger (Sect.~\ref{sec:cycle}).

\begin{table}[ht]
\centering\small
\caption{Checks against Samelson \cite{Samelson2001a,Samelson2001b}.}
\label{tab:checks}
\begin{tabular}{lll}
\toprule
Quantity & Refs.~\cite{Samelson2001a,Samelson2001b} & This work\\
\midrule
Period of the limit cycle, $\gamma = 0.1280$ & 24.176 & 24.1752\\
Period of the unstable orbit $p_1$, $\gamma = 0.1315$ & 24.479 & 24.4793\\
Leading Floquet exponent of $p_1$ & 0.0253 & 0.02534\\
Maximum of the return map, $A^*$ & 1.826 & 1.8260\\
Range of $A$ on the section & 1.78 to 1.92 (figure axes) & 1.7814 to 1.9109\\
Section curve $V_1(A)$ & $-2.1379A + 8.0763$ & $-2.1379A + 8.0762$\\
Flip to period $2T$ & $\gamma \approx 0.1292$ & between 0.1290 and 0.1292\\
Onset of chaos & $\gamma \approx 0.1309$ & between 0.1308 and 0.1310\\
Lyapunov exponent, per unit time & 0.01608 & 0.01694\\
\bottomrule
\end{tabular}
\end{table}

\begin{figure}[ht]
\centering\includegraphics[width=\linewidth]{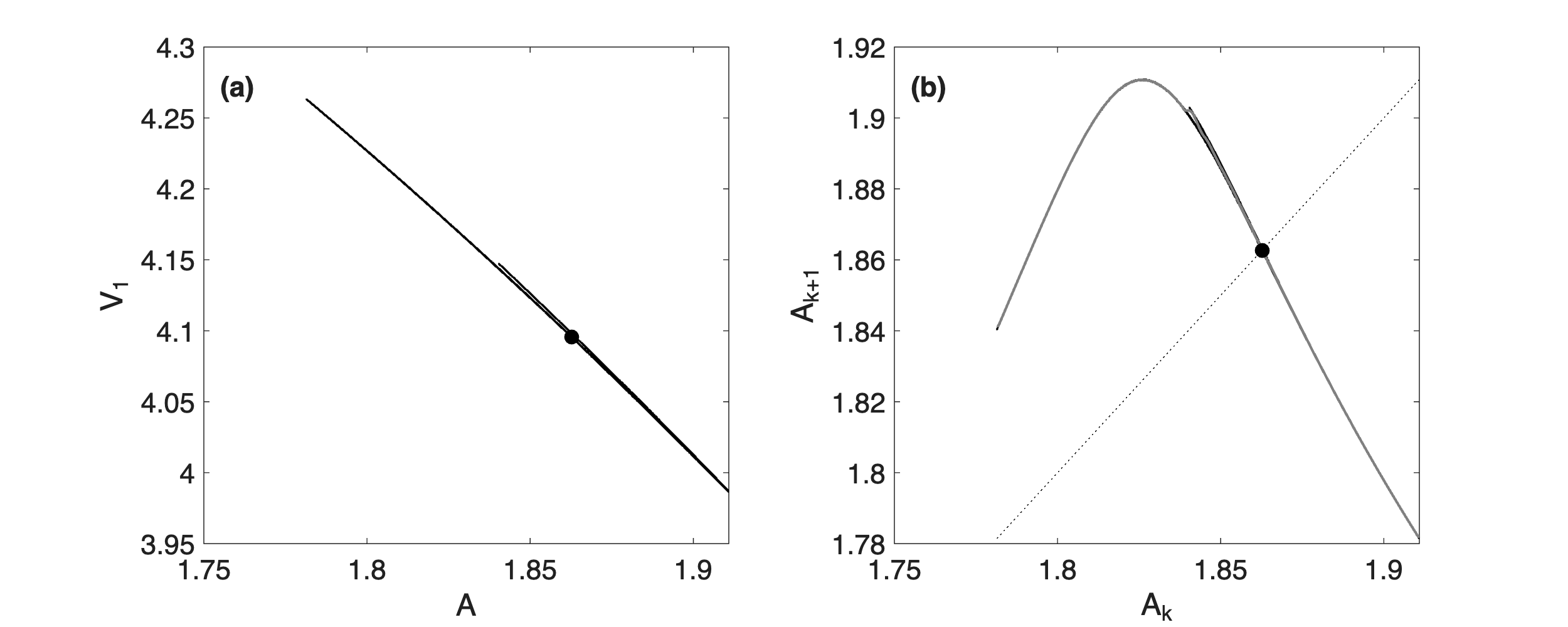}
\caption{The section and the return map. (a) The attractor on the section $\mathcal{P}$, projected on the
$(A, V_1)$ plane, from 25\,000 returns; the dot is the fixed point $p_1$. (b) The return map $A_{k+1}$
against $A_k$, with the fitted single-hump map (grey) and the diagonal.}
\label{fig:section}
\end{figure}

\begin{figure}[ht]
\centering\includegraphics[width=\linewidth]{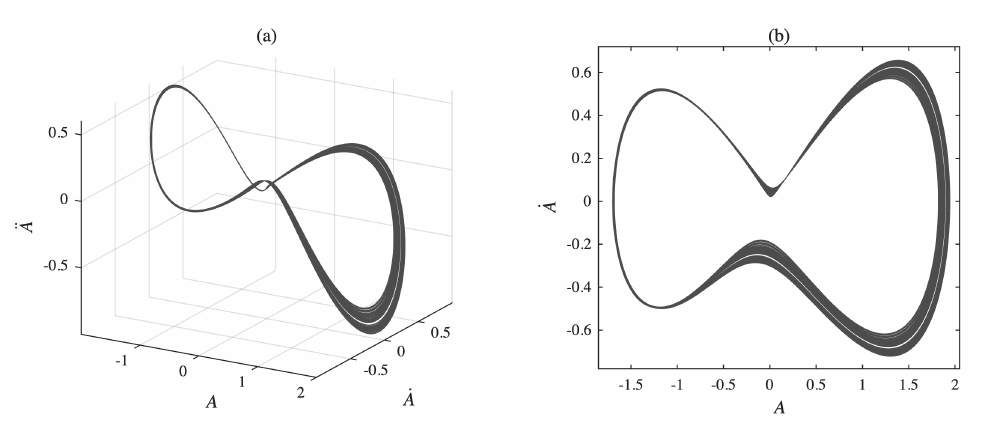}
\caption{The chaotic attractor at $\gamma = 0.1315$, 150 returns. (a) In the differential embedding
$(A, \dot A, \ddot A)$. (b) Its projection on the $(A, \dot A)$ plane. The two lobes are the positive
and negative maxima of the wave.}
\label{fig:attractor}
\end{figure}

Figure~\ref{fig:section} shows the section and the return map of the wave amplitude. The map has a
single hump with its maximum at $A^* = 1.8260$, an increasing branch to the left and a decreasing branch
to the right, and it carries the interval $[1.7814, 1.9109]$ into itself. It is not quite a curve. The
section points scatter about a fitted branch line by $\delta = 3.8\times10^{-4}$ (rms), on a branch of
length $L = 0.13$, and near $A = 1.84$ a thin second sheet of the attractor, folded back by the
contraction, makes a small hook. Figure~\ref{fig:attractor} shows the attractor in the differential
embedding $(A, \dot A, \ddot A)$.

The contraction that keeps the attractor thin is moderate. The fixed point $p_1$ of the map, the orbit of period $T_1 = 24.4793$, has Floquet multipliers \[ -1.8597, \quad 0.1368, \quad 0.0516, \quad 0.0456, \quad 0.0433, \quad 0.0422,
\quad -0.00075 .
\]
The slowest contraction is by a factor of 7 per return, against a factor of $e^{-32}$ in the
R\"ossler flow \cite{ChaosBook}. The Kaplan--Yorke estimate of the dimension \cite{KaplanYorke1979}, with the Lyapunov exponent
of Sect.~\ref{sec:cycle} and the slowest contraction rate of $p_1$ in place of the next exponent, is $1 + 0.4136/1.99 \approx 1.2$ on the section and 2.2 for the flow. An attractor of dimension 2.2 is not a
surface, and the sections below say at what scale that matters.

\section{The periodic orbits}
\label{sec:orbits}

\subsection{Multiple shooting from the one-dimensional map}

The single hump suggests the coding used throughout. A point of the section is labeled 0 if
$A < A^*$ and 1 if $A > A^*$, and a periodic orbit is named by the itinerary of its points. Samelson
found his orbits by taking the periodic points of the fitted one-dimensional map, lifting them to the
section by fitted curves $V_j(A)$, and correcting them with Newton's method on the flow. I follow his
method with one change. I solve for all $n$ section points of an orbit of period $n$ at once, by multiple
shooting \cite{ChaosBook}. The unknowns are the points $x_1, \ldots, x_n$, the equations are
$P(x_k) = x_{k+1}$ with $x_{n+1} = x_1$, and each Newton step uses the exact Jacobian matrices of $P$, so
each integration lasts one return. Single shooting over $n$ returns, which I tried first, drifts to
neighboring orbits once the multiplier of $P^n$ reaches a few hundred, and misses or duplicates about
half the orbits above period 10. With multiple shooting every orbit converges to a residual of
$5\times10^{-11}$ or better, each has the itinerary that was asked for, and no two are alike.

The candidate itineraries are the primitive cyclic binary words without the block 00, which never
occurs in a long trajectory. There are 267 of them through period 15, and 184 converge to orbits of
the flow. These include all 157 of Samelson's orbits and 27 more (Table~\ref{tab:new}). The 27 are weakly
unstable, with leading Floquet exponents $\ln|\Lambda_p|/T_p$ of 0.0125 to 0.0195, against 0.0153 to
0.0253 for Samelson's. Samelson remarked that the gaps in the coverage of the attractor by his orbits
suggested weakly unstable orbits of longer period, and these seem to be them. The other 83 words did not
converge from points lifted from the map, nor from points of the attractor (Sect.~\ref{sec:attractorseeds}).
They are words the flow does not realize. Of the 83, 77 are excluded by the kneading sequence of the
one-dimensional map and six by the pruning front of the return map (Sect.~\ref{sec:symbolic}).
Table~\ref{tab:cycles} lists the orbits through period 8.

\begin{table}[ht]
\centering\small
\caption{The 27 orbits through period 15 not listed by Samelson \cite{Samelson2001b}, with their leading
Floquet exponents. Words are in the smallest cyclic rotation; 0 is the left (increasing) branch of the
map and 1 the right.}
\label{tab:new}
\begin{tabular}{cp{12.5cm}}
\toprule
Period & Orbit (word, $\ln|\Lambda_p|/T_p$)\\
\midrule
7 & 0110111 (0.0148)\\
11 & 01010110111 (0.0160), 01101110111 (0.0161)\\
12 & 010101111011 (0.0167), 011011101111 (0.0156)\\
13 & 0101010110111 (0.0164), 0101011011111 (0.0125), 0101011111011 (0.0183), 0101101011111 (0.0195),
     0101101110111 (0.0166), 0101110110111 (0.0164), 0110111011111 (0.0167), 0110111110111 (0.0126)\\
14 & 01010110111011 (0.0151), 01010111111011 (0.0184), 01011010110111 (0.0138), 01011110110111 (0.0140),
     01101110111111 (0.0171)\\
15 & 010101010110111 (0.0170), 010101101110111 (0.0175), 010101110110111 (0.0171), 010101111111011 (0.0191),
     010110111010111 (0.0157), 010110111011111 (0.0177), 010111110110111 (0.0157), 011011101110111 (0.0175),
     011011101111111 (0.0178)\\
\bottomrule
\end{tabular}
\end{table}

\begin{table}[ht]
\centering\small
\caption{The prime orbits through period 8: itinerary $p$, period $n_p$ in returns, period $T_p$ in time,
and leading Floquet multiplier $\Lambda_p$. The only word of period 3 without 00, 011, has no orbit.}
\label{tab:cycles}
\begin{tabular}{rrrr}
\toprule
$p$ & $n_p$ & $T_p$ & $\Lambda_p$\\
\midrule
1 & 1 & 24.4793 & $-1.8597$\\
01 & 2 & 48.8037 & $-2.7199$\\
0111 & 4 & 97.6738 & $-7.7319$\\
01011 & 5 & 121.9831 & $-7.6241$\\
01111 & 5 & 122.0668 & $10.015$\\
010111 & 6 & 146.5049 & $21.470$\\
011111 & 6 & 146.5971 & $-23.721$\\
0101011 & 7 & 170.7413 & $14.256$\\
0101111 & 7 & 170.9569 & $-33.463$\\
0110111 & 7 & 170.7522 & $-12.593$\\
0111111 & 7 & 171.0507 & $39.637$\\
01010111 & 8 & 195.2976 & $-57.992$\\
01011111 & 8 & 195.4496 & $68.972$\\
01111111 & 8 & 195.5442 & $-78.441$\\
\bottomrule
\end{tabular}
\end{table}

The multipliers give a check and a warning. By Eq.~(\ref{eq:div}) the seven multipliers of the return
map along an orbit must satisfy $\sum_i \ln|\Lambda_{p,i}| = -0.854470\,T_p$. For $p_1$ and the period-2 orbit the two sides agree to $2\times10^{-6}$. For longer orbits they do not.
When the multipliers are computed as the eigenvalues of the product of the $n_p$ Jacobian matrices, the
strongly contracting ones fall below rounding error once the product contracts by more than about
$10^{-16}$. The relative discrepancy is $2\times10^{-3}$ at $n_p = 4$ and 0.2 at $n_p = 10$, and by
$n_p = 20$ some contracting multipliers come out as zero. The leading multiplier is not affected. The dynamical zeta function of Sect.~\ref{sec:cycle} uses only the leading multiplier, and the spectral determinant uses the contracting ones only through factors $1 - \Lambda^r \approx 1$.

\subsection{Starting points from the attractor}
\label{sec:attractorseeds}

Starting points lifted from the one-dimensional map fail beyond period 15, because they land on the wrong
sheet of the attractor (Sect.~\ref{sec:reach}). Points of the attractor itself lie on the right sheets in
all seven variables. For each word without 00 I look along a trajectory of $4\times10^6$ returns for a stretch whose itinerary follows the word twice in succession, or failing that once. The $n$ section points of the stretch that comes back closest to itself start the multiple shooting. With the
return map compiled (a C version of the Runge--Kutta integrator, which agrees with the MATLAB version to
$10^{-12}$), the trajectory takes half a minute and Newton's method on every word through period 26 a few
minutes on a desktop computer. The result is 15\,130 prime orbits through period 26, each converged to a
residual below $10^{-10}$, each with the itinerary asked for, and none a duplicate.

\begin{figure}[ht]
\centering\includegraphics[width=0.62\linewidth]{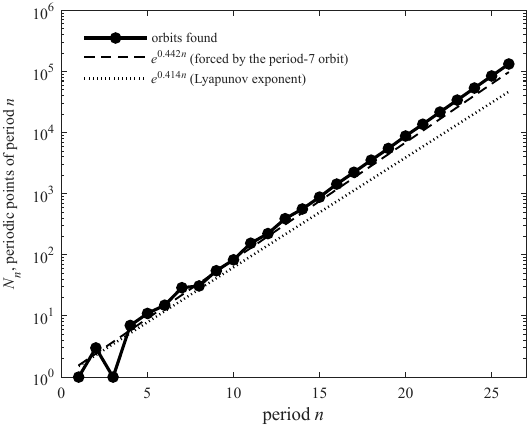}
\caption{Growth of the number of periodic points. $N_n$ is the number of periodic points of period $n$
among the 15\,138 orbits through period 26. The lines are the growth rates forced by the period-7 orbit
($e^{0.442n}$, Sect.~\ref{sec:entropy}) and given by the Lyapunov exponent. The points from period 16 on
come from starting points taken on the attractor.}
\label{fig:census}
\end{figure}

Table~\ref{tab:counts} gives the numbers by period, and Fig.~\ref{fig:census} the number $N_n$ of
periodic points of period $n$, $N_n = \sum_{n_p | n} n_p$, the sum running over the prime orbits whose
period divides $n$. From period 11 on, $\ln(N_n)/n$ lies between 0.451 and 0.459, and from period 16 to
26 between 0.4534 and 0.4545; the slope of $\ln N_n$ over periods 16 to 26 is 0.4531.

\begin{table}[ht]
\centering\small
\caption{Words and orbits by period $n$: primitive words without 00, words allowed by the kneading sequence $K$ of the one-dimensional map, the prime orbits found, the number $N_n$ of periodic points, and $\ln(N_n)/n$. At every period the words allowed by the pruning front (pasts of 12 symbols) are the orbits found.}
\label{tab:counts}
\setlength{\tabcolsep}{4.5pt}
\begin{tabular}{rrrrrr@{\hspace{2.2em}}rrrrrr}
\toprule
$n$ & no 00 & by $K$ & found & $N_n$ & $\frac{\ln N_n}{n}$ & $n$ & no 00 & by $K$ & found & $N_n$ & $\frac{\ln N_n}{n}$\\
\midrule
1 & 1 & 1 & 1 & 1 & 0 & 14 & 58 & 40 & 38 & 563 & 0.4524\\
2 & 1 & 1 & 1 & 3 & 0.5493 & 15 & 90 & 60 & 58 & 881 & 0.4521\\
3 & 1 & 0 & 0 & 1 & 0 & 16 & 135 & 90 & 88 & 1\,439 & 0.4545\\
4 & 1 & 1 & 1 & 7 & 0.4865 & 17 & 210 & 134 & 132 & 2\,245 & 0.4539\\
5 & 2 & 2 & 2 & 11 & 0.4796 & 18 & 316 & 200 & 193 & 3\,543 & 0.4540\\
6 & 2 & 2 & 2 & 15 & 0.4513 & 19 & 492 & 300 & 290 & 5\,511 & 0.4534\\
7 & 4 & 4 & 4 & 29 & 0.4810 & 20 & 750 & 450 & 436 & 8\,807 & 0.4542\\
8 & 5 & 3 & 3 & 31 & 0.4292 & 21 & 1\,164 & 676 & 652 & 13\,721 & 0.4537\\
9 & 8 & 8 & 6 & 55 & 0.4453 & 22 & 1\,791 & 1\,017 & 979 & 21\,695 & 0.4539\\
10 & 11 & 7 & 7 & 83 & 0.4419 & 23 & 2\,786 & 1\,542 & 1\,482 & 34\,087 & 0.4538\\
11 & 18 & 14 & 14 & 155 & 0.4585 & 24 & 4\,305 & 2\,319 & 2\,225 & 53\,647 & 0.4538\\
12 & 25 & 17 & 17 & 223 & 0.4506 & 25 & 6\,710 & 3\,530 & 3\,382 & 84\,561 & 0.4538\\
13 & 40 & 30 & 30 & 391 & 0.4591 & 26 & 10\,420 & 5\,331 & 5\,095 & 132\,863 & 0.4537\\
\midrule
 & & & & & & 1--26 & 29\,346 & 15\,779 & 15\,138 & & \\
\bottomrule
\end{tabular}
\end{table}

Whether all the orbits have been found can be checked against the symbolic dynamics. The pruning front
of Sect.~\ref{sec:symbolic}, estimated from a separate trajectory of $4\times10^6$ returns, forbids no
orbit that was found. Every word it allowed through period 20 had been found, and through period 26 it
allowed eight more, with leading multipliers between $1.5\times10^4$ and $8.6\times10^5$. Newton's method found all eight from the first of ten stretches of the new trajectory, which brings the total to 15\,138. The front is estimated
from a finite trajectory, and an undersampled front errs toward forbidding words that exist. The largest
future seen among $N_p$ points with a given past agrees with the true bound to about $\ln(N_p)/h$ symbols. That is some 33 symbols for the kneading sequence but only 15 to 20 for a past of 8 or 12 symbols. ``Found but
not allowed'' (none) is therefore the sharper check. Pasts of 8 symbols give the same table as pasts of 12, and shorter trajectories of $2\times10^5$ and $4\times10^5$ returns, run with the C version of the integrator, left the eight words unexplained as well (the shorter one forbade one orbit that exists). An
orbit so unstable that the trajectory seldom comes near it could still be missed by both the search and the estimate of the front. A failure of Newton's method from one starting point is no proof that an
orbit is absent; the last eight had failed once before. With those reservations the list through period
26 appears to be complete.

\subsection{A search ordered by stability}
\label{sec:stabsearch}

The orbits that matter most for the Lyapunov exponent (Sect.~\ref{sec:cycle}) are the long, weakly
unstable ones, and a search by length reaches them slowly. The itinerary of an orbit $p$ turns up in a
trajectory of $N$ returns roughly $N n_p/|\Lambda_p|$ times. The most frequent itineraries of a given
length belong to the least unstable orbits, and the trajectory provides their starting points. Trying
every itinerary of length 27 to 44 that occurs at least $0.02\,N n e^{-9}$ times in $N = 4\times10^6$
returns gives 13\,448 more orbits, of periods 27 to 43. Of these, 67 have $\ln|\Lambda_p| \le 9$, all
of periods 27 to 34; none of periods 35 to 43 does. The least unstable orbit of each period has
$\ln|\Lambda_p| \approx 7.7$ to 8.2 through period 32, and 9.2 to 10.9 from period 35 on. The smallest
growth rate $\ln|\Lambda_p|/n_p$ at each period is 0.23 to 0.30, well below the Lyapunov exponent but
well above zero. The orbits with $\ln|\Lambda_p| \le 9$ appear to be all found, 944 of them through
period 26 and 67 beyond. One such orbit of period 31, seen in a shallower search, fell below the
detection threshold of this one; its weight $n_p/|\Lambda_p|$ is about 0.004, which sets the
completeness of the set.

\section{Symbolic dynamics}
\label{sec:symbolic}

\subsection{The one-dimensional coding and its kneading sequence}

With the coding of Sect.~\ref{sec:orbits} the leading multiplier of every orbit has the sign
$(-1)^{\#1}$, where $\#1$ is the number of 1s in its itinerary ($-1.86$ for $p_1$, $+10.0$ for 01111).
This is the sign rule of a map that increases on the 0 branch and decreases on the 1 branch. Since the
block 00 never occurs, the covering dynamics is the full binary shift with 00 removed (the golden-mean
shift), whose topological entropy is $\ln[(1 + \sqrt5)/2] = 0.4812$ per return. The flow has less. For a
map of an interval with a single maximum the allowed itineraries are fixed by one sequence, the kneading
sequence $K$, which is the itinerary of the critical value \cite{MilnorThurston1988}. Read off a long trajectory as the largest future that occurs in the order of the map, it is
\[
K = 1011011111010101011111011011101011110111111010101011\ldots .
\]
Each future $s_1 s_2 \ldots$ is placed in that order by its topological coordinate
$\gamma = 0.c_1c_2\ldots$ (binary), with $c_k = s_1 + \cdots + s_k \pmod 2$ \cite{Cvitanovic1988}; the
symbol $\gamma$ is used for this coordinate only in this section. The kneading value is
$\kappa = \gamma(K) = 0.85391$. A unimodal map with this kneading sequence has the periodic itineraries
none of whose shifts exceeds $\kappa$, and the smallest zero of its kneading determinant gives its
topological entropy, 0.4555 per return \cite{MilnorThurston1988}. Table~\ref{tab:counts} lists the words
$K$ allows at each period. Through period 8 they are the orbits of the flow. From period 9 on $K$ allows
more, two at period 9 and 236 at period 26.

\subsection{The partition through the homoclinic tangencies}

The line $A = A^*$ is an approximation to the partition the flow needs. For a map that folds once, the
partition that gives every orbit its correct name runs through the primary homoclinic tangencies
\cite{GrassbergerKantz1985}, and on a thin attractor these lie close to, but not on, the critical point of
the one-dimensional map. They can be found in the full section. At each point of a trajectory I push a
tangent vector forward with the exact Jacobians of the return map, which gives the unstable direction
$u$, and pull a covector back, which gives the normal $w$ to the stable directions. The quantity
$c = |w \cdot u|$ vanishes where an unstable manifold is tangent to a stable one
\cite{GiovanniniPoliti1992}. Near a tangency the angle passes linearly through zero, and I fit
$c = |k d + q d^2|$, with $d = A - A_t$ the distance along the branch from the tangency $A_t$. The
quadratic term is needed; a plain V fitted over a window of half-width $5\times10^{-3}$ puts $A_t$
$10^{-4}$ too low.

\begin{figure}[ht]
\centering\includegraphics[width=\linewidth]{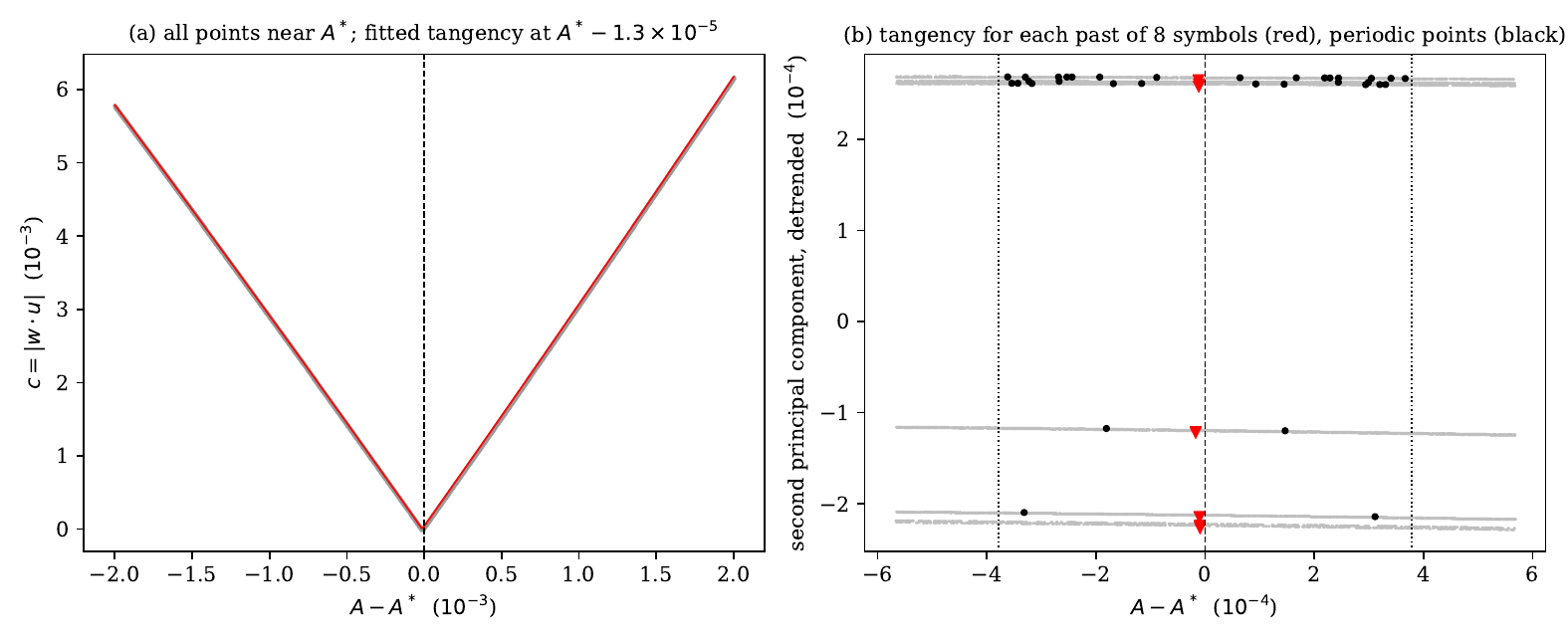}
\caption{The partition near $A^*$. (a) The alignment $c = |w \cdot u|$ of the unstable direction with
the stable directions, for the points of $1.6\times10^6$ returns within $2\times10^{-3}$ of $A^*$
(grey, nearly hidden), and the fitted curve $|k d + q d^2|$ (red), which vanishes at the tangency,
$1.3\times10^{-5}$ below $A^*$ (dashed). (b) The points within $1.5\,\delta$ of $A^*$, in $A$ and the
second principal component (detrended in $A$), which fall on three bundles of sheets. Red triangles are
the tangencies fitted for each past of 8 symbols, black dots the 33 periodic points within $\delta$ of
$A^*$ through period 26, and the dotted lines mark $\pm\delta$.}
\label{fig:tangency}
\end{figure}

With $1.6\times10^6$ returns, 70\,000 of them within $5\times10^{-3}$ of $A^*$, the fit is sharp
(Fig.~\ref{fig:tangency}a). It gives $A_t - A^* = -1.26\times10^{-5}$, unchanged to $10^{-7}$ in either
half of the trajectory and with the window halved, and the points scatter about the fitted curve by
$5\times10^{-6}$ in $A$. The sheets of the attractor are told apart by their past. Points whose last $m$
symbols agree lie on one bundle of sheets, since the past fixes the unstable leaf. A separate fit for
each past of up to 12 symbols (174 pasts of 12 symbols have enough points) places the tangencies between
$-1.8\times10^{-5}$ and $-0.9\times10^{-5}$ from $A^*$, a spread set mostly by the last three symbols
(Fig.~\ref{fig:tangency}b). The partition is therefore the line $A = A^* - 1.3\times10^{-5}$, bent by a
few times $10^{-6}$ from sheet to sheet. Its offset from $A^*$ is a thirtieth of $\delta$.

Naming each periodic point against the tangency for its own past gives every orbit through period 26 the
same name as the line $A = A^*$. So does a surface fitted through the tangencies over the second and
third principal components of the section. The periodic point closest to the partition is
$7.6\times10^{-5}$ from it, on an orbit of period 25. That is six times the offset of the partition from
$A^*$ and about eight times the range of the offset from sheet to sheet. The names are sound through
period 26, and the partition through the tangencies holds as far as it can be tested here.

\subsection{The pruning front}

\begin{figure}[ht]
\centering\includegraphics[width=\linewidth]{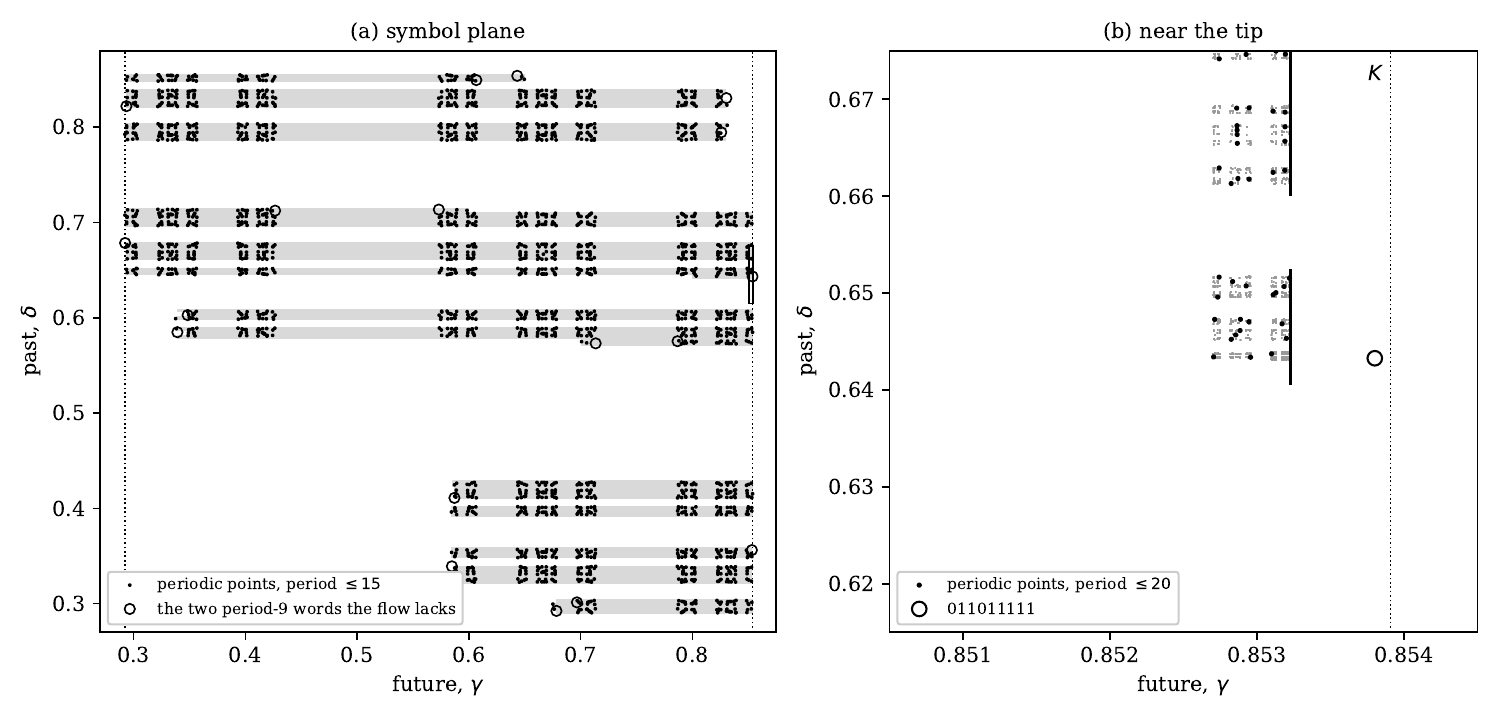}
\caption{The pruning front in the symbol plane. (a) Each grey strip is the range of the future $\gamma$
of the points of the attractor with one past of eight symbols, from $4\times10^5$ returns. The dots are
the periodic points of the 184 orbits through period 15, the circles the points of the two period-9 words
that the kneading sequence allows and the flow lacks, and the dotted lines the limits set by the kneading
sequence. (b) The small box near the tip in (a), with points of the attractor (grey), periodic points
through period 20, the front (solid) and the kneading limit (dotted). A point of 011011111 lies between
the front and the kneading limit. The axes label the past coordinate $\delta$; it is $\delta_s$ in the text.}
\label{fig:front}
\end{figure}

For the return map of the section the bound on the futures depends on the past as well. The points whose
last $m$ symbols form a past $p$ have futures bounded by a sequence $K(p)$. The set of these bounds is the pruning front of Cvitanovi\'c et al.\ \cite{Cvitanovic1988}, and the shift of the tangency with the
past, above, is the front seen in the section. Both $K$ and $K(p)$ can be read off a long trajectory as
the largest and smallest futures of all its points and of the points with each past. In the symbol plane
(Fig.~\ref{fig:front}) each point is placed by its future $\gamma$ and its past
$\delta_s = 0.d_1d_2\ldots$, with $d_k = s_0 + s_{-1} + \cdots + s_{1-k} \pmod 2$. Points with the same past
of $m$ symbols lie in one horizontal strip of height $2^{-m}$, and the front is the edge of the occupied
part of each strip.

The front lies close to the unimodal limit. In most strips the largest future is within
$7\times10^{-4}$ of $\kappa$, which makes the front nearly the straight line $\gamma = \kappa$. In a few
strips it is cut back further, to $\gamma \approx 0.83$, 0.65 and 0.60. Two properties of the front of a map that folds once follow from its topology \cite{ChaosBook,Cvitanovic1988}. The first holds here.
Every strip with a mirror image across $\delta_s = 1/2$ has the same front to $10^{-11}$, and the strips
without one are those whose mirror image would contain 00. The second, monotonicity, does not hold. With either of the two rules for the past used in Ref.~\cite{ChaosBook}, one half of the plane is nearly monotone and the other is not, and with the plain binary expansion of the past symbols the half with $s_0 = 0$ is monotone and the other is not. In every convention the front fails to be monotone on at least one half. The steps that break
monotonicity, about $6\times10^{-4}$ in $\gamma$, are some twenty times the accuracy with which the
trajectory fixes the front.

I do not know the reason, but one candidate can be stated precisely. The derivation assumes a
homeomorphism of the plane, with one orientation everywhere. The two-dimensional map that the
attractor is closest to, spanned by the expanding direction and the slowest contracting one, has a
Jacobian whose contracting factor, about 0.14, is positive everywhere. Its expanding factor is negative
on the 1 branch and positive on the 0 branch (the sign rule above). The map therefore preserves
orientation on one branch and reverses it on the other, which no diffeomorphism of a disc does. The
third direction, with multiplier 0.05, not much smaller than the second, is what makes the full map
consistent. The attractor is not quite two-dimensional, and neither of the two once-folding cases of
Ref.~\cite{Cvitanovic1988} applies to it in full.

\subsection{Where the one-dimensional grammar fails}
\label{sec:grammar}

The front and the kneading sequence first disagree at period 9. The words
\[
010110111 \qquad\text{and}\qquad 011011111
\]
are allowed by $K$ but lie just outside the front, and the flow has no orbit with either name. For
011011111 the clearest case is near the tip (Fig.~\ref{fig:front}b). One of its points lies at
$\gamma = 0.85380$, inside the kneading limit 0.85391 but beyond 0.85323, the largest future seen for
any point of the attractor with the same past; four more of its points are outside the front by
$10^{-3}$ to $9\times10^{-3}$. For 010110111 the margins are only $10^{-7}$ to $2\times10^{-6}$. The
margins agree to two figures with those from a trajectory four times as long. They do not seem to come from
sampling the front too thinly. The small margins may explain why a trajectory can follow these words for
a whole period (Sect.~\ref{sec:noise}).

That the return map is then not a unimodal map follows from a forcing argument. The flow has the
period-13 orbit 0101011011111. In the order of the map every shift of the two period-9 words lies
between the largest and smallest shifts of this word. By the realization theorem of Milnor and Thurston
\cite{MilnorThurston1988} and the intermediate value theorem, a continuous unimodal map with a periodic
point of that itinerary has both period-9 orbits as well. The flow has the one and not the others.

The topological zeta function of the orbits shows the failure term by term. Truncated at order $N$,
\begin{equation}
1/\zeta_{\rm top}(z) = \prod_p \left(1 - z^{n_p}\right)
\label{eq:zetatop}
\end{equation}
is a polynomial \cite{ChaosBook}. For the 15\,138 orbits its coefficients from $z^0$ to $z^{26}$ are
\[
1,\ -1,\ -1,\ 1,\ -1,\ -1,\ 1,\ -1,\ 1,\ 1,\ -1,\ -1,\ 1,\ -3,\ 1,\ 3,\ -5,\ 1,\ 5,\ -3,\ -3,\ 3,\ -1,\
-1,\ 7,\ -7,\ 5 .
\]
For the golden-mean shift the product is $1 - z - z^2$, and everything from order 3 on is pruning; the
first term, $+z^3$, is the missing orbit 011. For a unimodal map the coefficients are fixed by the
kneading sequence. On the interval that the map carries into itself they are
$a_i = \prod_{j=1}^{i}(-1)^{s_j}$, with $s_j$ the symbols of $K$, and so are always $\pm1$
\cite{MilnorThurston1988}. The coefficients of the flow agree with these through order 8. From order 9 to
13 the differences are those made by the two missing period-9 orbits. Removing them multiplies the zeta
function by $(1 - z^9)^{-2} = 1 + 2z^9 + \cdots$. As long as nothing else is missing, the
coefficient at order $i$ is then $a_i + 2a_{i-9}$. This gives the change of $+2$ at order 9 and the $-3$ at
order 13. From period 14 on the flow lacks further words that $K$ allows, and at most orders from 13 on
the coefficients are $\pm3$, $\pm5$ or $\pm7$. No kneading sequence gives coefficients other than $\pm1$,
so no unimodal map whatever has the orbits of the flow and no others. The forcing argument shows less, that the flow
lacks orbits which its own kneading sequence, or any unimodal map with its period-13 orbit, would have.

The one-dimensional grammar thus fails at period 9 although the attractor is thin,
$\delta \approx 4\times10^{-4}$, comparable to the accuracy of $10^{-4}$ at which the return map of the
Lorenz flow is unimodal \cite{ChaosBook}. Fang \cite{Fang1995} defined, for maps of H\'enon type, the
length up to which every periodic orbit obeys the grammar of a single one-dimensional map, and found
10 for the H\'enon map at $a = 1.4$, $b = 0.16$ and at least 12 for the R\"ossler flow. Here the words
allowed by the kneading sequence and the orbits of the flow agree through period 8.

\section{Template and braids}
\label{sec:template}

\subsection{The horseshoe template}

\begin{figure}[ht]
\centering\includegraphics[width=0.62\linewidth]{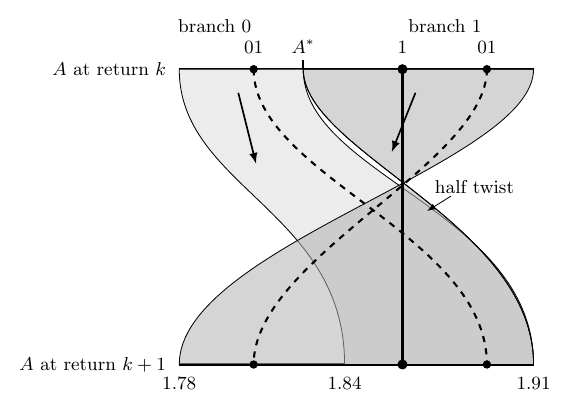}
\caption{The horseshoe template, drawn as one return of the branch line to itself. Branch 0 ($A < A^*$)
returns with its order preserved and no crossing; branch 1 ($A > A^*$) returns reversed, with a half
twist, and lands over branch 0. The strands of the orbits 1 (solid) and 01 (dashed) are drawn at their
positions on the branch line; they cross twice in one return, and their linking number is 1.}
\label{fig:template}
\end{figure}

\begin{figure}[ht]
\centering\includegraphics[width=\linewidth]{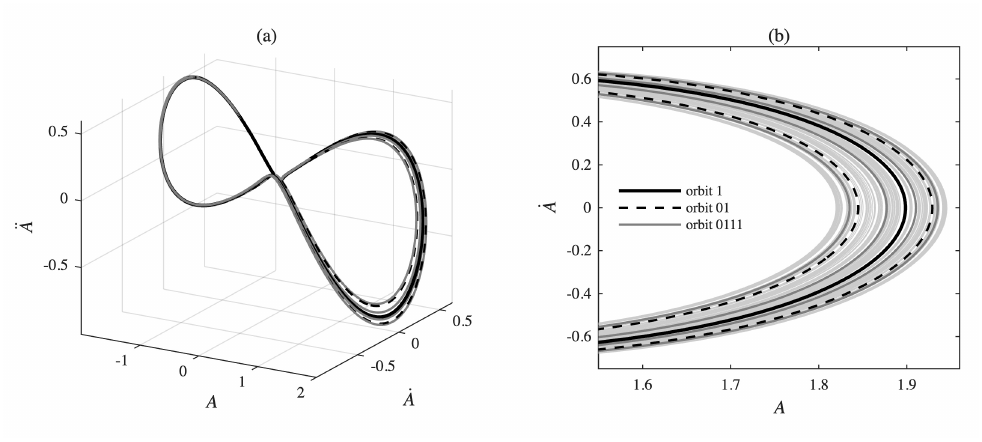}
\caption{Linked orbits. (a) The orbits 1, 01 and 0111 on the attractor. (b) The same orbits in the
$(A, \dot A)$ plane near the positive maximum of $A$, where the band is widest and the strands separate;
the attractor is in light grey.}
\label{fig:linked}
\end{figure}

The orbits are organized by Smale's horseshoe template (Fig.~\ref{fig:template}). It has two branches
joined along the branch line, the left branch (symbol 0, the increasing side of the map) with no twist
and the right branch (symbol 1) with a half twist. For a single-hump map this is the expected answer. It
is the template of the R\"ossler attractor in its two-branch regime \cite{Letellier1995} and of the
chaotic lasers and chemical oscillators analyzed in the early 1990s (see Ref.~\cite{Boulant1997} and references therein); the method was applied early to an NMR laser \cite{Tufillaro1991} and to a vibrating string \cite{Tufillaro1995}. The orbits supply a test, in the manner of Mindlin et al.\ \cite{Mindlin1990}, with
the relative rotation rates of Ref.~\cite{Tufillaro1990} as an earlier form of the linking integers. The
template is identified from the lowest orbits and then checked against the higher ones
\cite{Tufillaro1992}, and a template can also be written as a framed braid \cite{MelvinTufillaro1991}. A template predicts the linking number of every pair of periodic orbits from their symbol sequences alone. I measured the linking numbers of the 27 orbits of
period 10 or less (351 pairs) in three-dimensional embeddings of the flow and compared them with the
prediction. Figure~\ref{fig:linked} shows the three lowest orbits winding about one another in the band.

In the delay embedding $(A(t), A(t-6), A(t-12))$ all ten pairs of orbits through period 5 match the
template, 20 of 21 through period 6, and 45 of 55 through period 7 (Table~\ref{tab:lk}). Of the ten
disagreements nine are off by one and one, the pair 0101111 and 0111111, by two. The differential
embedding $(A, \dot A, \ddot A)$, built from the vector field, gives the horseshoe with the opposite
sign convention and a similar level of agreement (all through period 5, 20 of 21 through period 6, 48 of
55 through period 7), with every disagreement by one. The two embeddings disagree on different pairs;
they share four of their disagreements at period 7. In each embedding one of the four templates one
could draw for a two-branch map fits, the horseshoe in the delay embedding and its mirror image in the
differential one. These are one template seen with opposite orientations, since the handedness of an
embedding is a convention. The other three, the reverse horseshoes among them, fail from period 2, and a
horseshoe with a global torsion (an extra full twist of the whole band) changes the lowest linking
number, lk$(1, 01) = 1$, and is excluded by it. The identification rests on the orbits of low period,
where it is clean, and the longer orbits are a consistency check that passes less often as the period
grows.

\begin{table}[ht]
\centering\footnotesize
\caption{Linking numbers of the orbits of period $\le 7$, measured in the delay embedding / predicted by
the horseshoe template.}
\label{tab:lk}
\setlength{\tabcolsep}{3.5pt}
\begin{tabular}{l*{10}{c}}
\toprule
 & 01 & 0111 & 01011 & 01111 & 010111 & 011111 & 0101011 & 0101111 & 0110111 & 0111111\\
\midrule
1       & 1/1 & 2/2 & 2/2 & 2/2 & 3/3 & 3/3 & 3/3 & 3/3 & 3/3 & 3/3\\
01      &     & 3/3 & 4/4 & 4/4 & 5/5 & 5/5 & 5/5 & 6/6 & 5/5 & 6/6\\
0111    &     &     & 8/8 & 8/8 & 9/10 & 10/10 & 11/11 & 12/12 & 10/11 & 12/12\\
01011   &     &     &     & 10/10 & 12/12 & 12/12 & 12/13 & 14/14 & 13/13 & 14/14\\
01111   &     &     &     &       & 12/12 & 12/12 & 14/14 & 13/14 & 13/14 & 13/14\\
010111  &     &     &     &       &       & 15/15 & 16/16 & 18/18 & 16/16 & 18/18\\
011111  &     &     &     &       &       &       & 17/17 & 18/18 & 16/17 & 17/18\\
0101011 &     &     &     &       &       &       &       & 19/19 & 19/18 & 20/20\\
0101111 &     &     &     &       &       &       &       &       & 19/19 & 19/21\\
0110111 &     &     &     &       &       &       &       &       &       & 20/20\\
\bottomrule
\end{tabular}
\end{table}

\subsection{Where three dimensions fail}

A template is a three-dimensional object, and the flow lives in eight dimensions. The attractor must
first be placed in three dimensions without the sheets of its branched manifold cutting through one
another, and here they do. Table~\ref{tab:emb} gives, for six embeddings and the best of the four
templates in each, the number of pairs whose measured linking number differs from the horseshoe
prediction, among pairs with both periods at most $p$, with the closest approach between any two orbits
in that class.

\begin{table}[ht]
\centering\footnotesize
\caption{Template mismatches among pairs of orbits with both periods $\le p$ (number of pairs in
parentheses), in six embeddings, and the closest approach $d_p$ between orbits in the class, in the
first three principal components. The principal components are an unscaled rotation of the model
variables, in the units of $A$; the attractor has size $\approx 1$.}
\label{tab:emb}
\setlength{\tabcolsep}{3.5pt}\begin{tabular}{lccccccc}
\toprule
Embedding & $p\le4$ (3) & $p\le5$ (10) & $p\le6$ (21) & $p\le7$ (55) & $p\le8$ (91) & $p\le9$ (190) & $p\le10$ (351)\\
\midrule
Delay, $A(t), A(t-6), A(t-12)$ & 0 & 0 & 1 & 10 & 15 & 54 & 128\\
Differential, $A, \dot A, \ddot A$ & 0 & 0 & 1 & 7 & 21 & 60 & 138\\
Principal components 1--3 & 1 & 8 & 17 & 51 & 84 & 182 & 337\\
Principal components 1, 2, 4 & 1 & 8 & 17 & 51 & 86 & 185 & 344\\
PC 1, 2 and a rotation of 3, 4 & 1 & 8 & 17 & 51 & 84 & 183 & 338\\
Delay with $\tau = 8$ & 3 & 10 & 21 & 55 & 91 & 190 & 351\\
\midrule
Closest approach $d_p$ & $2.7\times10^{-3}$ & $1.1\times10^{-3}$ & $5.4\times10^{-4}$ & $3.9\times10^{-4}$ & $2.5\times10^{-4}$ & $9.7\times10^{-5}$ & $1.2\times10^{-5}$\\
\bottomrule
\end{tabular}
\end{table}

Three things point to the geometry and away from the numerics. First, the disagreements are small, one
disputed crossing pair in all but one case. The Gauss linking integral, which needs no projection,
reproduces the crossing counts to within $10^{-3}$ of an integer on the pairs whose crossing count was
in doubt. Second, the disagreements concentrate where orbits pass close. Among pairs of period 10 or
less whose closest approach is below $3\times10^{-4}$ the delay embedding disagrees with the template on
74 per cent, and among the rest on 34 per cent. Third, the embeddings that flatten the attractor, the
principal components, fail from period 4, and the delay embedding with $\tau = 8$ from period 2. The two
that follow the dynamics fail last, but beyond period 7 they disagree with each other on most pairs,
which no numerical resolution would cure.

The reason is the moderate contraction of Sect.~\ref{sec:model}. With a slowest contraction of 0.14 per
return, a decay rate of $\ln(0.14)/24.41 = -0.081$ per unit time, the Kaplan--Yorke dimension of the
attractor is about 2.2. The embedding theorems guarantee a one-to-one picture of such an attractor only
in more than about four dimensions. In three, sheets may pass through one another, and the long orbits,
which visit the folded parts, show that here they do. A dimension above 2 does not by itself forbid a
three-dimensional template, since the attractors of three-dimensional flows have such dimensions too.
What matters is how close the sheets come compared with the orbits, which Sect.~\ref{sec:reach} measures.
The template is the right description of the skeleton of low period. Whether a branched manifold of
dimension 3 in a four-dimensional embedding organizes the full set is an open question.

\subsection{Braid types}

The template gives more than linking numbers. Since all crossings on the horseshoe have one sign, the
braid of any collection of orbits is the positive permutation braid of the map's action on their
periodic points ordered along the branch line. The braid carries a Thurston--Nielsen type (finite order,
reducible or pseudo-Anosov) and an entropy, the least topological entropy of any orientation-preserving
homeomorphism of the disc that has that collection of orbits with that braiding
\cite{Boyland1994,Hall1994a}. I used braids of this kind on the periodic orbits of a bouncing ball
\cite{Tufillaro1994}; the relative rotation rates turn out to be the abelianization of the braid of a set
of orbits, which is why they cannot detect its Thurston--Nielsen type \cite{Tufillaro2026c}. Here I built the braids from the periodic points of the one-dimensional map. I classified them with the train-track algorithm of Bestvina and Handel \cite{BestvinaHandel1995} as implemented in braidlab \cite{braidlab}, for
every orbit of period 10 or less and every pair and triple of the eleven orbits of period 7 or less.
Table~\ref{tab:braids} gives the single orbits.

\begin{table}[ht]
\centering\footnotesize
\caption{Thurston--Nielsen types of the single orbits of period $\le 10$, the braid entropy per return,
and the one-dimensional forcing entropy (the least entropy of an interval map containing an orbit with
the same permutation \cite{Block1980,Hall1994a}). The finite-order orbits are the torus-knot pairs
$\alpha_{m/n}$ of Holmes and Williams \cite{HolmesWilliams1985}; the reducible orbits are period doublings
$10 * P$ of a horseshoe word $P$ \cite{Holmes1986}; the pseudo-Anosov orbits come in saddle-node pairs.
Blank entries were not computed.}
\label{tab:braids}
\begin{tabular}{lllcc}
\toprule
Period & Orbits & Type & Braid entropy & 1-D forcing entropy\\
\midrule
1, 2 & 1, 01 & finite order & 0 & 0\\
4 & 0111 & reducible ($10*01$) & 0 & 0\\
5 & 01011, 01111 & finite order, $\alpha_{2/5}$ & 0 & 0.414\\
6 & 010111, 011111 & reducible ($10*101$, $10*100$) & 0 & 0.241\\
7 & 0101011, 0110111 & pseudo-Anosov (a saddle-node pair) & 0.4421 & 0.4421\\
7 & 0101111, 0111111 & finite order, $\alpha_{3/7}$ & 0 & 0.382\\
8 & 01010111, 01011111, 01111111 & reducible (doublings) & 0 & \\
9 & 010101011, 010111011 & pseudo-Anosov (a pair) & 0.3771 & 0.4307\\
9 & 010101111, 011101111 & pseudo-Anosov (a pair) & 0.3971 & 0.3971\\
9 & 010111111, 011111111 & finite order, $\alpha_{4/9}$ & 0 & \\
10 & all seven & reducible (doublings) & 0 & \\
\bottomrule
\end{tabular}
\end{table}

The classification is what the theory of horseshoe braid types leads one to expect for the words that
survive the pruning. Holmes and Williams \cite{HolmesWilliams1985} proved that the horseshoe has one pair
of $(m, n)$ torus-knot orbits for each rational $m/n$ in $(0, 1/2)$, and these are the finite-order
braids. Holmes \cite{Holmes1986} showed that period doubling and its generalizations embed copies of the
horseshoe in itself, and the reducible braids come from these. Hall \cite{Hall1994a} organizes the
remaining orbits by a rotation interval. De Carvalho and Hall \cite{deCarvalhoHall2002}, adding a
``decoration,'' conjecture that within each decoration the braids are pseudo-Anosov and the forcing
order is the unimodal order, and they check the type and entropy of about 15\,600 orbits by computer.

The pruning here removes every word containing 00 and more besides. What survives includes the
finite-order pairs with $m/n = 2/5, 3/7, 4/9, \ldots \to 1/2$, their period doublings, and a thin set of
others, of which the first is the period-7 pair 0101011, 0110111. That pair is Hall's orbit $P_{2/5}$
(the cyclic rotations 1011010 and 1011011), the first of his family of pseudo-Anosov orbits, whose
entropy he tabulates as 0.442 \cite{Hall1994a}; the two period-9 entropies, 0.397 and 0.377, also appear
in his tables. The finite-order orbits form a ladder of rotation numbers about the fixed point (the
linking number of each with $p_1$, divided by its period, is $m/n$), as Gilmore and McCallum
\cite{GilmoreMcCallum1995} found for the forced Duffing oscillator. Every union of them with the fixed
point, the period-2 orbit and the period-doubled orbits is reducible with zero entropy, and these orbits
sit in the disc like the orbits of an integrable twist map. Of the 220 pairs and triples classified, 72
are pseudo-Anosov, and each of the 72 contains a pseudo-Anosov orbit. Samelson's list contains 0101011
but not its partner 0110111, which is one of the 27 orbits of Table~\ref{tab:new}.

\subsection{What depends on the embedding}

The one-dimensional map is intrinsic. The contracting directions can be collapsed without any
embedding, and what follows from the map holds in eight dimensions as well as in three, provided the
collapse does. That includes which symbol sequences are orbits, the orientation of each branch, the
forcing order and the interval entropy bound of Sect.~\ref{sec:entropy}. Linking numbers, knot types and
braid types as three-dimensional objects are not intrinsic. They need the branched manifold embedded in
$\mathbb{R}^3$, and for a flow of higher dimension that embedding is a choice. The braid type depends
less on the embedding than the knot type. Natiello and Solari \cite{NatielloSolari1994} and Solari et
al.\ \cite{Solari1996} read it off the Poincar\'e section as a map of a disc, with no embedding of the flow. They show by a global center-manifold argument that for a strongly contracting flow of higher
dimension the braids of the reduced two-dimensional map are those of the full system. How strong the
contraction must be is the question of Sect.~\ref{sec:reach}. Mindlin and Solari \cite{MindlinSolari1995}
showed that two delay embeddings of one observable, differing only in the delay, can give one orbit
inequivalent braid types with all crossings but one in common, much like the single disputed crossings
above.

The braids of Table~\ref{tab:braids} are built from the map's periodic points and are the
template's predictions. They describe the attractor seen through $A$ as far as the template holds; the
measured linking number of the period-7 pseudo-Anosov pair, for example, is 19 in the delay embedding
against the template's 18. Where they agree with the map, as for the quasi-one-dimensional orbits, the
embedded theory reproduces the intrinsic one. Where they differ the difference is instructive. The
finite-order orbit 01011 forces entropy 0.414 in any interval map but has a zero-entropy braid, because a
disc map may carry it as a rigid rotation and an interval map cannot. For a flow pinned to its
one-dimensional factor the interval statement is the relevant one.

The braid entropies come from train tracks, which give the entropy a braid forces but not the list of
orbits. Hall \cite{Hall1994b} showed that a pseudo-Anosov isotopy class can be represented by a map on a
thickened tree (a ``fat representative'') that stretches along the edges and contracts across them.
When the tree is chosen so that the representative has no spurious folds, it has the orbits the class
forces, up to finitely many border orbits, with the same entropy and Markov partition. Franks and
Misiurewicz \cite{FranksMisiurewicz1993} had built this object as a ``thick tree,'' and Solari and
Natiello \cite{SolariNatiello2005,NatielloSolari2011} give an algorithm that produces it from the braid of
a set of orbits. The fat representative of the braid of the period-13 orbit of Sect.~\ref{sec:grammar}
would list the orbits it forces as a disc map, each to be checked against the 15\,138 found. That would
test the disc-map description orbit by orbit, as the forcing argument tests the interval description. I
have not done this calculation. The orientation point of Sect.~\ref{sec:symbolic} bears on it, since the
theory of disc maps assumes a homeomorphism.

\section{Topological entropy}
\label{sec:entropy}

The orbits give the topological entropy in several ways, each resting on a different assumption, and the
order in which the estimates fall is a check on the assumptions (Table~\ref{tab:compare}).

The counts of Table~\ref{tab:counts} give $h \approx 0.453$ per return, from the slope 0.4531 of
$\ln N_n$ over periods 16 to 26. Such level-by-level estimates converge only as $O(1/n)$
\cite{ChaosBook}, and the slope depends on the range of periods fitted. Over seven ranges between periods
12 and 26 it lies between 0.4525 and 0.4548, and the slope of the counts of the words the kneading
sequence allows exceeds it in every range, by 0.0010 to 0.0029. The topological zeta function,
Eq.~(\ref{eq:zetatop}), settles faster. Its smallest positive zero $z_0$ gives $h = -\ln z_0$. Truncated
at $N = 8$, 12, 16, 20, 24 and 26 it gives $h = 0.4526$, 0.4502, 0.4545, 0.4539, 0.4537 and 0.4538, and
from $N = 19$ on it stays within 0.0002 of 0.4538 (Fig.~\ref{fig:zeta}a). The kneading determinant gives
0.4555 for the one-dimensional map, and the slope of the count of the words its kneading sequence allows
gives 0.4554.

\begin{figure}[ht]
\centering\includegraphics[width=0.66\linewidth]{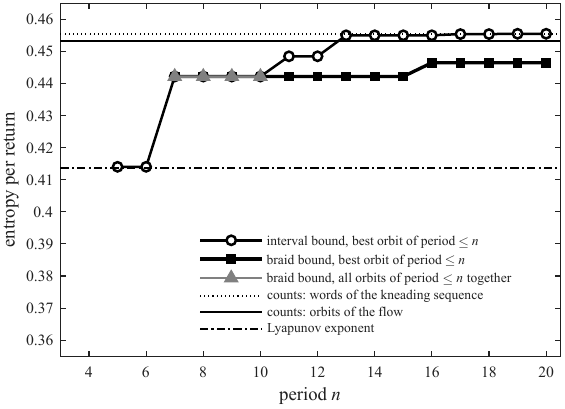}
\caption{Lower bounds on the topological entropy per return forced by the periodic orbits of period
$\le n$. The curves are the interval forcing entropy and the braid entropy of the best single orbit, and
the braid entropy of all the orbits of period $\le n$ taken together (through $n = 10$). The horizontal
lines are the slopes of $\ln N_n$ over periods 16 to 26 for the orbits of the flow (0.4531) and for the
words allowed by the kneading sequence (0.4554), and the Lyapunov exponent.}
\label{fig:entropy}
\end{figure}

The orbits also force lower bounds (Fig.~\ref{fig:entropy}). I computed the interval forcing entropy and
the braid entropy of each of the 1321 orbits of periods 3 to 20, placing the points on the branch line in
the order of the map read from their itineraries, so that no fitted map is needed. The braid of the
period-7 orbit 0101011 forces at least 0.4421 per return, and its interval forcing entropy is also
0.4421. The orbit is what Hall calls quasi-one-dimensional \cite{Hall1994a}, and for orbits of his family
the two bounds must agree. The agreement checks the calculation and is not independent evidence for
either assumption. The interval bound rises with the period, to 0.4550 at period 13 and 0.4555 at period
19, the entropy of the one-dimensional map. The first orbits to exceed the entropy of the flow are the
pair 0101011011111 and 0110111110111, at period 13. The margin is small. The period-13 bound exceeds the
largest of the fitted slopes of the counts by only 0.0002, and the period-19 bound by 0.0007, less than
the scatter of the slopes. The entropies alone therefore do not settle whether the flow collapses onto a
unimodal map, and the orbits of Sect.~\ref{sec:grammar} are needed. The braid bound, which assumes that
the return map acts on a disc with the horseshoe braids, does not exceed the entropy of the flow through
period 20. Its best orbit is 0101011011111011, at period 16, with 0.4464, and the braid of the period-13
orbit above forces only 0.3755. The braids of all 205 points of the orbits of period 10 or less, taken
together, force 0.4421, no more than 0101011 alone, and the remaining entropy of the flow must be carried
by longer orbits. Among the orbits of period 10 or less the lowest pseudo-Anosov braid entropy, 0.3771
for a period-9 pair, lies below its interval value 0.4307, which a disc map allows.

\begin{table}[ht]
\centering\small
\caption{Entropies and Lyapunov exponents per return, and what each estimate assumes.}
\label{tab:compare}
\begin{tabular}{llr}
\toprule
Quantity & Estimate (assumption) & Value\\
\midrule
Topological entropy & golden-mean shift, 00 pruned (covering dynamics) & 0.4812\\
 & kneading determinant (return map unimodal) & 0.4555\\
 & interval forcing, best orbit through period 20 (collapse onto that map) & 0.4555\\
 & block counts of a trajectory, blocks of 8--18 (partition, finite record) & 0.4541\\
 & topological zeta function, $N = 19$--26 (all orbits found) & 0.4538\\
 & slope of the counts, periods 16--26 (all orbits found, asymptotic growth) & 0.4531\\
 & braid forcing, best orbit through period 20 (disc map, horseshoe braids) & 0.4464\\
\midrule
Metric entropy & block entropy of the symbols, blocks of 8--18 (from above) & 0.423\\
\midrule
Lyapunov exponent & trajectory, $1.6\times10^6$ returns & $0.4136 \pm 0.0003$\\
 & orbits ordered by stability, with weakly unstable orbits, smoothed & 0.412--0.414\\
 & orbits ordered by period, $N = 26$ & 0.4198\\
 & Samelson \cite{Samelson2001b}, converted with $\langle T\rangle$ & 0.3925\\
\bottomrule
\end{tabular}
\end{table}

The estimates fall in the order of their assumptions. The covering dynamics allows the most. The
one-dimensional map allows less, but more than the flow has, since its grammar fails from period 9. The
estimates that use the orbits of the flow agree among themselves to about 0.001, which is the
uncertainty of each, and the braid bound stays below them. The topological entropy counts every orbit
equally. The metric entropy and the Lyapunov exponent weight the orbits by the natural measure, and the
gap between them and the topological entropy measures how unevenly that measure is spread over the
orbits. The block estimate of the metric entropy, 0.423, lies between, as an estimate that approaches the
Lyapunov exponent from above should if Pesin's formula holds for this attractor
\cite{LedrappierYoung1985}.

\section{Cycle expansions}
\label{sec:cycle}

\subsection{Setting up}

Each prime orbit $p$ has its period $n_p$ in returns, its period $T_p$ in time and its leading
multiplier $\Lambda_p$. The return map has one expanding direction, and the dynamical zeta function takes
the weight
\begin{equation}
t_p = \frac{z^{n_p}}{|\Lambda_p|}\, e^{\beta A_p} ,
\label{eq:tp}
\end{equation}
with $A_p$ the sum of an observable over the orbit \cite{Artuso1990a,ChaosBook}. I expand
$1/\zeta = \prod_p (1 - t_p)$ in powers of $z$ and keep every product of orbits (pseudo-orbit) whose
periods add to $N$ or less, keeping the first derivatives in $\beta$ for each observable along the way.
The averages then follow from the cycle averaging formulas \cite{Artuso1990a,ChaosBook}. For an observable
$a$ with orbit sums $A_p$,
\begin{equation}
\langle a \rangle = \frac{\langle A \rangle_\zeta}{\langle n \rangle_\zeta} , \qquad
\langle A \rangle_\zeta = {\sum}' (-1)^{k+1} \frac{A_{p_1} + \cdots + A_{p_k}}{|\Lambda_{p_1}\cdots\Lambda_{p_k}|},
\label{eq:avg}
\end{equation}
where the sum runs over the pseudo-orbits $\{p_1, \ldots, p_k\}$ of distinct prime orbits and
$\langle n \rangle_\zeta$ is the same sum with $A_p$ replaced by $n_p$. These are averages per return of
the map. I use three observables: $A_p = \ln|\Lambda_p|$, which gives the Lyapunov exponent per return;
the period $T_p$, which gives the mean return time; and the sum of the wave amplitude $A$ over the $n_p$
section points of the orbit, which gives the mean of $A$ on the section. With a single expanding
direction I use the expanding multiplier for the Lyapunov exponent; the comparison with a trajectory
below is the check. The whole calculation is one recursion over the orbits sorted by period (listed in
the appendix), and for the 15\,138 orbits through period 26 it takes about a second. Setting
$|\Lambda_p| = 1$ gives the topological zeta function of Eq.~(\ref{eq:zetatop}).

\begin{figure}[ht]
\centering\includegraphics[width=\linewidth]{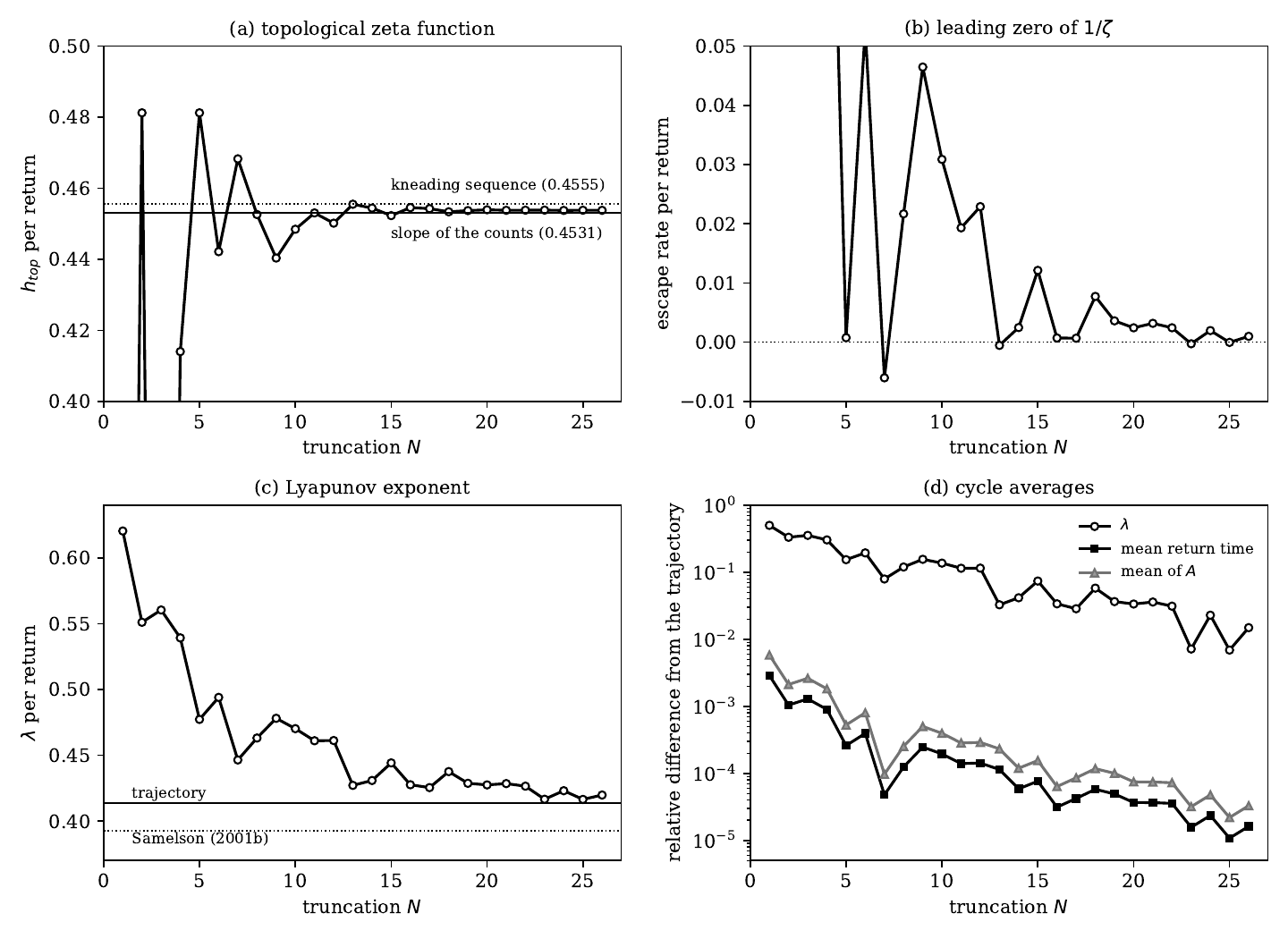}
\caption{Cycle expansions of the prime orbits through period 26, truncated at total period $N$.
(a) The entropy from the smallest zero of the topological zeta function, with the slope of the counts
and the kneading value. (b) The escape rate from the smallest zero of the dynamical zeta function.
(c) The Lyapunov exponent per return, with the value from a trajectory of $1.6\times10^6$ returns and
Samelson's value converted with the mean return time. (d) The relative difference of the cycle averages
from the trajectory values.}
\label{fig:zeta}
\end{figure}

The expansion converges quickly for a uniformly hyperbolic map with a finite grammar \cite{ChaosBook}.
This map has neither. The orbits that pass near the critical point are only weakly unstable, and the
pruning front is not a finite list of forbidden words. Table~\ref{tab:expansion} and
Fig.~\ref{fig:zeta} show what that costs.

\begin{table}[ht]
\centering\small
\caption{Cycle expansions of the prime orbits through period 26, truncated at total period $N$: the
escape rate $\gamma_e$ from the dynamical zeta function and from the spectral determinant, the Lyapunov
exponent per return $\lambda$ from each, and the mean return time and the mean of $A$ on the section from
the dynamical zeta function. The last row gives the values from long trajectories.}
\label{tab:expansion}
\begin{tabular}{rrrcccc}
\toprule
$N$ & $\gamma_e$, $1/\zeta$ & $\gamma_e$, $\det$ & $\lambda$, $1/\zeta$ & $\lambda$, $\det$ & $\langle T\rangle$ & $\langle A\rangle$\\
\midrule
 2 & 0.0703 & 0.1082 & 0.5510 & 0.5659 & 24.4345 & 1.85577\\
 4 & 0.1205 & 0.1320 & 0.5392 & 0.5412 & 24.4310 & 1.85522\\
 6 & 0.0529 & 0.0544 & 0.4940 & 0.4970 & 24.4187 & 1.85333\\
 8 & 0.0217 & 0.0219 & 0.4631 & 0.4648 & 24.4121 & 1.85232\\
10 & 0.0309 & 0.0310 & 0.4702 & 0.4705 & 24.4139 & 1.85258\\
12 & 0.0229 & 0.0229 & 0.4612 & 0.4616 & 24.4126 & 1.85239\\
14 & 0.0025 & 0.0031 & 0.4308 & 0.4319 & 24.4105 & 1.85207\\
16 & 0.0007 & 0.0013 & 0.4276 & 0.4285 & 24.4099 & 1.85197\\
18 & 0.0077 & 0.0072 & 0.4376 & 0.4367 & 24.4105 & 1.85207\\
20 & 0.0024 & 0.0026 & 0.4275 & 0.4279 & 24.4100 & 1.85199\\
22 & 0.0024 & 0.0025 & 0.4265 & 0.4267 & 24.4100 & 1.85198\\
24 & 0.0020 & 0.0019 & 0.4230 & 0.4229 & 24.4097 & 1.85194\\
26 & 0.0010 & 0.0010 & 0.4198 & 0.4198 & 24.4095 & 1.85191\\
\midrule
Trajectory & 0 & 0 & 0.4136 & 0.4136 & 24.4091 & 1.85185\\
\bottomrule
\end{tabular}
\end{table}

\subsection{Escape rate and smooth averages}

On an attractor nothing escapes. The smallest zero of $1/\zeta$ must then lie at $z = 1$ and the escape
rate $\gamma_e = \ln z_0$ must vanish. The escape rate falls, with oscillations, from 0.62 at $N = 1$ to
0.023 at $N = 12$, and from $N = 23$ on it stays within 0.002 of zero ($-0.0003$, 0.0020, 0.0000 and
0.0010 at $N = 23$ to 26). The orbits through period 26, with their multipliers, cover the attractor to
about two parts in a thousand. The mean return time and the mean of $A$ converge well. At $N = 26$ the
orbits give $\langle T \rangle = 24.4095$ and $\langle A \rangle = 1.85191$, against $24.4091 \pm 0.0001$
and $1.85185 \pm 0.00001$ from a trajectory of $4\times10^5$ returns, relative differences of
$2\times10^{-5}$ and $3\times10^{-5}$. The difference falls by about two orders of magnitude between
$N = 1$ and $N = 26$ (Fig.~\ref{fig:zeta}d).

\subsection{The Lyapunov exponent}

The Lyapunov exponent converges much more slowly. A trajectory of $1.6\times10^6$ returns with its
Jacobian matrices gives $\lambda = 0.4136 \pm 0.0003$ per return, or 0.01694 per unit time. Two shorter
runs, with time steps 0.02 and 0.01, give $0.4130 \pm 0.0004$ and $0.4147 \pm 0.0010$, and no dependence
on the step size is seen at the level of 0.002. The cycle expansion approaches the trajectory value from
above and with oscillations, from 0.4702 at $N = 10$ and 0.4275 at $N = 20$ to 0.4166, 0.4230, 0.4165
and 0.4198 at $N = 23$ to 26. It is still 0.7 to 2.3 per cent high, some hundreds of times further from
the trajectory value, in relative terms, than the smooth averages.

Samelson \cite{Samelson2001b} gives $0.01608 \pm 0.00001$ per unit time from the last 15\,000 returns of a
trajectory, which is 0.3925 per return with the mean return time 24.409, five per cent below the value
above. The scatter of my estimates between independent pieces of trajectory suggests that 15\,000 returns
carry an uncertainty of about $10^{-4}$ per unit time, ten times the quoted one and a tenth of the
difference. The orbits reproduce Samelson's period and leading Floquet exponent of $p_1$
(Table~\ref{tab:checks}), and the model is the one he used. I do not know where the difference comes from. The
cycle expansion ordered by stability converges to the larger value (Sect.~\ref{sec:repair}).

The theory offers two remedies for slow convergence \cite{ChaosBook}, and neither helps here by itself.
The spectral determinant, computed with all seven multipliers of each orbit and all repeats, agrees with
the dynamical zeta function to within 0.003 in $\lambda$ and 0.002 in the escape rate from
$N \approx 10$ on, and to four figures at $N = 26$ (Table~\ref{tab:expansion}). Its faster convergence in
the standard examples rests on a finite grammar and uniform hyperbolicity. Ordering the expansion by
stability, keeping the pseudo-orbits with $|\Lambda_{p_1}\cdots\Lambda_{p_k}| \le \Lambda_{\max}$, does no
better with the orbits through period 26 alone, with a sharp cutoff or one smoothed by
$f(\Lambda) = 1 - (\Lambda/\Lambda_{\max})^2$ \cite{ChaosBook}. The exponent is lowest, 0.416 to 0.418,
near $\ln\Lambda_{\max} = 7$ to 7.5, and rises beyond, because the set complete by period to 26 is
complete by stability only to about $\ln|\Lambda| = 7.5$. The least unstable orbit beyond period 26, of
period 31, has $\ln|\Lambda| = 7.66$.

\subsection{Where in state space}

\begin{figure}[ht]
\centering\includegraphics[width=\linewidth]{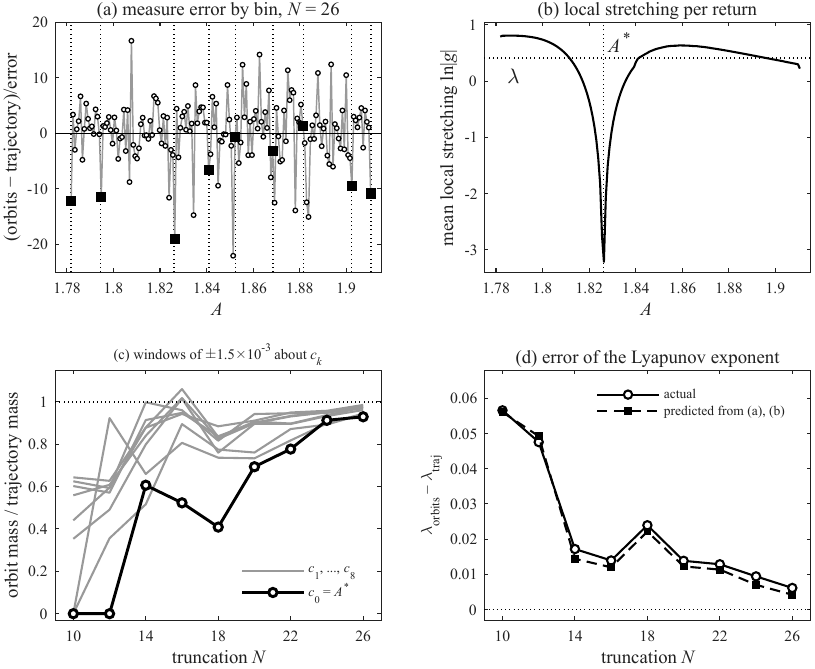}
\caption{Where the expansion fails. (a) The difference between the measure of $A$ from the orbits
($N = 26$) and from a trajectory of $1.6\times10^6$ returns, in 160 bins, in units of the standard error;
filled squares mark the bins that hold the critical orbit $c_0, \ldots, c_8$ (dotted lines). (b) The mean
local stretching per return in each bin; the dotted lines mark $A^*$ and the Lyapunov exponent. (c) The
measure from the orbits in windows of $\pm1.5\times10^{-3}$ about each $c_k$, as a fraction of the
trajectory measure, against the truncation $N$. (d) The error of the Lyapunov exponent from the orbits,
and the error predicted from (a) and (b).}
\label{fig:where}
\end{figure}

The natural measure of a region is itself a cycle average, with the number of points of each orbit in
the region as the observable. The measure of $A$ on the section can then be computed from the orbits, bin
by bin, and compared with a histogram of a long trajectory. In 40 bins and against $2\times10^6$ returns,
the root-mean-square difference, in units of the standard error, falls from 121 at $N = 10$ to 6.3 at
$N = 26$. The difference that remains at $N = 26$ is not spread evenly (Fig.~\ref{fig:where}a, 160
bins). On average the orbits fall short in the bins that hold the critical point $A^*$ and its images
$c_k = f^k(A^*)$, by 8.0 standard errors, against an excess of 0.7 in the other bins. Individual bins
vary, and the images beyond $c_5$ are too uncertain, at this bin width, to be placed in a single bin. The
cleaner test is the measure in windows of $\pm1.5\times10^{-3}$ about $c_0, \ldots, c_8$. At $N = 26$ the
orbits carry 0.93 to 0.99 of the trajectory measure in each, and the window about $A^*$ is the emptiest
(Fig.~\ref{fig:where}c). For the Ulam map, whose critical orbit ends on a fixed point, the natural measure has square-root singularities on the critical orbit \cite{ChaosBook}. By analogy, the windows test the corresponding region for an aperiodic critical orbit.

This is also where the Lyapunov exponent is decided. The local stretching per return, the mean of
$\ln|g|$ over the points of a bin, with $g$ the growth of a tangent vector over one return, is about
$+0.8$ at the left end of the interval and falls to $-3.2$ in the bin that holds $A^*$
(Fig.~\ref{fig:where}b). If the orbits carry too little measure there, they make the Lyapunov exponent
too large. The prediction $\sum_{\rm bins} (\mu_{\rm cyc} - \mu_{\rm traj})\langle\ln|g|\rangle$, with
160 bins, accounts for 84 to 104 per cent of the error of the Lyapunov exponent for $N = 10$ to 22, and
for 74 and 69 per cent at $N = 24$ and 26 (Fig.~\ref{fig:where}d). The remainder is probably the
coarseness of the bins next to $A^*$, where $\ln|g|$ goes to $-\infty$; with bins four times wider the
prediction accounts for only 60 per cent at $N = 26$. At $N = 26$ the region within $\pm3\times10^{-3}$
of $A^*$ is short of $1.6\times10^{-3}$ of measure and contributes $+0.0040$ to the error, and the
shortfall on the images of $A^*$ and the excess elsewhere nearly cancel. At period 26 the Lyapunov
exponent is too large mainly because the orbits carry too little measure next to the critical point,
where the stretching is strongly negative.

\subsection{Repairing the expansion}
\label{sec:repair}

The orbits that carry the missing measure are long and weakly unstable, and they are the orbits found by
the search by stability of Sect.~\ref{sec:stabsearch}. The total weight $\sum n_p/|\Lambda_p|$ of the
orbits of each period with $\ln|\Lambda_p| \le 9$ is 0.76 at period 18 and 0.05 at period 26. It lies
between 0.05 and 0.11 at periods 27 to 31, is 0.03 and 0.02 at periods 32 and 34, and no such orbit was
found at period 33 or at periods 35 to 43. The orbits with $\ln|\Lambda_p| \le 9$ thus appear to form a
finite set of about a thousand, although there is no known lower bound on the growth rates of orbits in
general \cite{ChaosBook}. An expansion ordered by stability can be made complete to that level, which the
set of all orbits through period 26 is not.

\begin{figure}[ht]
\centering\includegraphics[width=\linewidth]{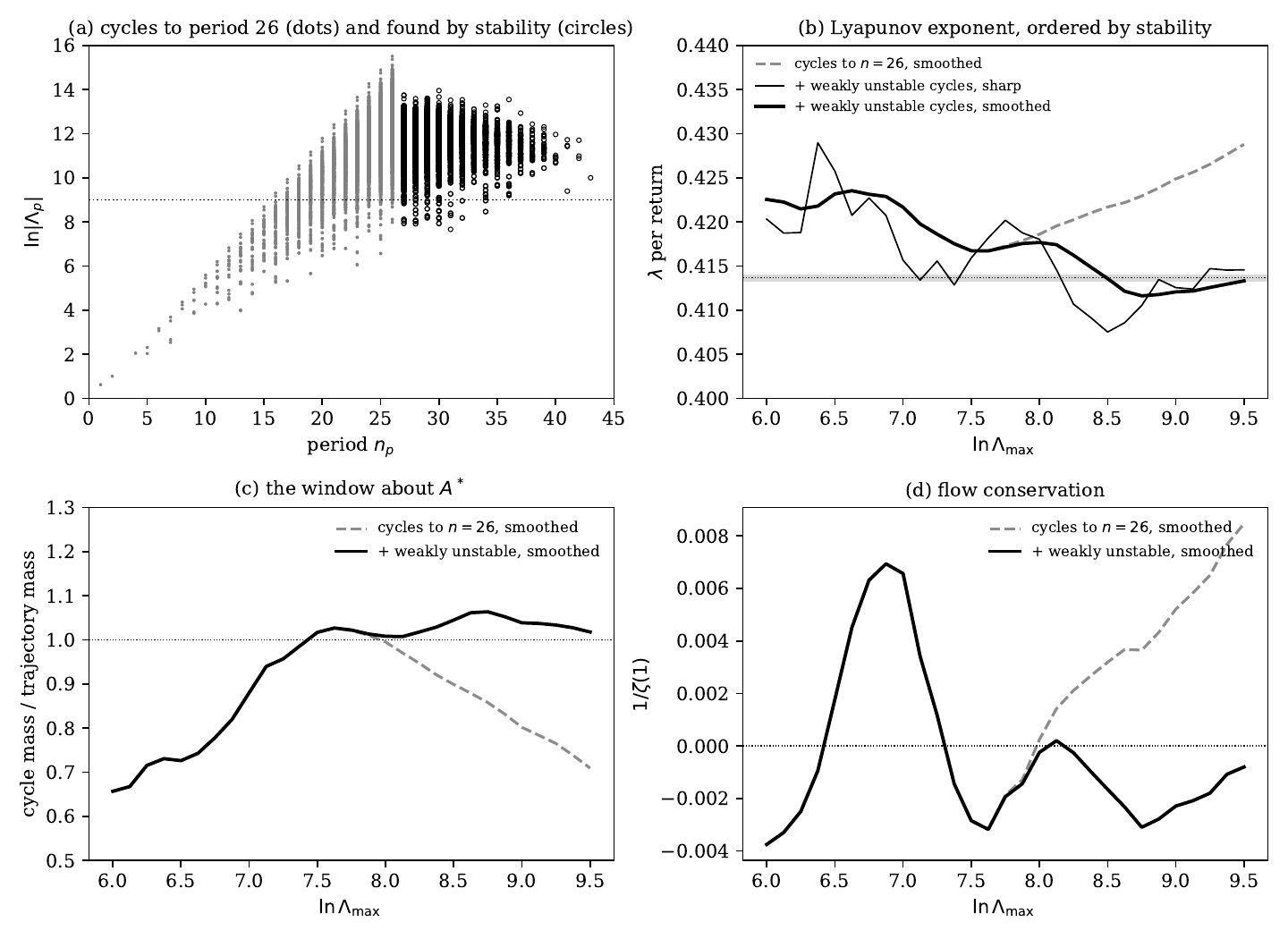}
\caption{Repairing the expansion. (a) $\ln|\Lambda_p|$ against period for the orbits through period 26
(dots) and the orbits of periods 27 to 43 found by the search by stability (circles); the dotted line is
$\ln|\Lambda_p| = 9$. (b) The Lyapunov exponent from the expansion ordered by stability, against the
cutoff $\ln\Lambda_{\max}$, for the orbits through period 26 alone (dashed) and with the weakly unstable
orbits, sharp and smoothed (thin and thick lines); the grey band is the trajectory value. (c) The measure
from the orbits in the window of $\pm1.5\times10^{-3}$ about $A^*$, as a fraction of the trajectory
measure. (d) The sum rule $1/\zeta(1)$, which should vanish.}
\label{fig:repair}
\end{figure}

Figure~\ref{fig:repair} shows the result. With the weakly unstable orbits included and the smoothed
cutoff, the Lyapunov exponent lies between 0.4116 and 0.4136 for $\ln\Lambda_{\max} = 8.5$ to 9.5
(0.4136, 0.4121 and 0.4133 at 8.5, 9.0 and 9.5), against $0.4136 \pm 0.0003$ from the trajectory.
Without them it climbs steadily, to 0.4288 at 9.5, as the incompleteness of the set at long periods
takes over. With the smoothed cutoff the window about $A^*$ fills, to 1.02 to 1.06 of the trajectory
measure, against 0.80 and 0.71 for the orbits through period 26 alone at $\ln\Lambda_{\max} = 9$ and
9.5. The sum rule $1/\zeta(1) = 0$ holds to about 0.003, against 0.003 to 0.009 for the orbits through
period 26 alone. The set is complete only to $\ln|\Lambda| \approx 9$, and the values at 9.25 and 9.5 may
be affected by orbits not yet found. The sharp cutoff does as well on average but swings by $\pm0.005$
from one cutoff to the next, and the smoothing is needed. About a thousand orbits ordered by stability
thus do better for the Lyapunov exponent than the 15\,138 orbits through period 26 ordered by period, but
only once the set is complete to the chosen stability.

\section{How far each description reaches}
\label{sec:reach}

\subsection{The thickness and the old estimate}

Everything in Sects.~\ref{sec:symbolic} and \ref{sec:template} rests on one geometric fact, that the
attractor is close to a branched two-manifold, and the descriptions differ in what else they need. The
embedded template needs that manifold placed in $\mathbb{R}^3$ without self-crossing; the
one-dimensional map needs only that the sheets be unresolved by the partition. For a hyperbolic flow in
three dimensions the collapse onto a template is the theorem of Birman and Williams
\cite{BirmanWilliams1983}, built on Williams' branched manifolds \cite{Williams1974}, and this attractor,
with its fold, is almost certainly not uniformly hyperbolic. What I can do is say, in numbers, how far
each description reaches, and check it against the orbits.

\begin{figure}[ht]
\centering\includegraphics[width=0.8\linewidth]{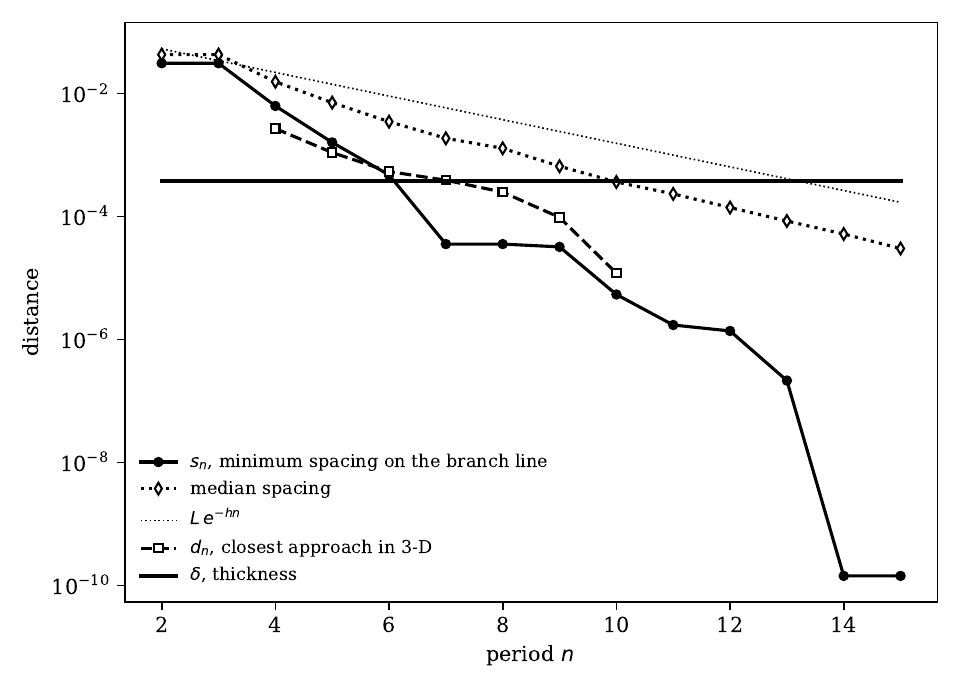}
\caption{Spacings of the periodic orbits against period $n$, and the thickness $\delta$ of the
attractor. $s_n$ is the smallest distance in $A$ between section points of two different orbits of
period at most $n$; the median is over all neighboring pairs; $L e^{-hn}$ is the uniform-spacing
estimate with $h = 0.44$; $d_n$ is the closest approach in three dimensions (principal components 1--3)
between two orbits of period at most $n$, computed through period 10.}
\label{fig:resolution}
\end{figure}

Let $\delta$ be the transverse thickness of the attractor as the map sees it, the rms deviation of the
section points from the fitted branch line, $\delta = 3.8\times10^{-4}$ on a branch line of length
$L = 0.13$. The contraction sets it. With the slowest contracting multiplier $|\Lambda_2| = 0.14$ per
return, the sheet separations $|\Lambda_2|^k L$ are $1.8\times10^{-2}$, $2.5\times10^{-3}$,
$3.6\times10^{-4}, \ldots$. The first is the hook visible in Fig.~\ref{fig:section}, and the third is
close to $\delta$, as it would be if the scatter about the map came mainly from sheets the map cannot see.
All distances here are in the unscaled variables of the model. A description that treats the attractor
as a line, or as a surface in three dimensions, cannot tell apart two things closer than $\delta$. The
question is at what period the periodic orbits come that close, and the answer depends on which two
things are to be told apart. Figure~\ref{fig:resolution} shows the relevant distances.

The first estimate is an old one. The number of periodic points grows as $e^{hn}$, and their spacing on the branch line falls as $L e^{-hn}$. The map stops resolving them when that spacing reaches
$\delta$, at
\begin{equation}
n^* \approx \frac{1}{h}\ln\frac{L}{\delta} \approx 13 .
\label{eq:nstar}
\end{equation}
Crutchfield and Packard \cite{CrutchfieldPackard1983} found a cutoff of this kind for the logistic map
with noise, the word length at which the noise fills the symbolic cylinders. Cvitanovi\'c et al.\
\cite{Cvitanovic1988} observed for the H\'enon map that after $n$ iterations each fold, of thickness set
by the contracting eigenvalue, contains at most one periodic point of period $n$, so that the periodic
points resolve the attractor to order $b^n$. Fang \cite{Fang1995} turned the comparison into a test from
the spread of the kneading sequences across the sheets, and Plumecoq and Lefranc
\cite{PlumecoqLefranc2000b} related the error in the placement of a partition to the smallest cylinder it
can resolve. What the orbits of a flow allow is to ask the estimate three separate questions and see how
each is answered.

\subsection{Distinct orbits}

Whether the map can still separate its periodic orbits is a question about a typical pair of
neighboring periodic points, and the median spacing answers it. It crosses $\delta$ at period 10
($3.65\times10^{-4}$ against $3.78\times10^{-4}$), three periods before Eq.~(\ref{eq:nstar}). The
difference is one of counting. The 205 section points of the orbits of period 10 or less are more than the $e^{10h} \approx 80$ of the estimate (with $h = 0.44$), since every point of every shorter orbit counts too, and their
median spacing is close to $L\ln 2/205 = 4.4\times10^{-4}$, the value for that many points scattered at
random. Beyond period 10 the starting points supplied by the map can no longer be counted on to separate
neighboring orbits, and starting points from the attractor are needed (Sect.~\ref{sec:attractorseeds}).
The grammar of the map fails one period earlier, at period 9 (Sect.~\ref{sec:grammar}).

The minimum spacing $s_n$ behaves differently. It crosses $\delta$ at period 7 and is $10^{-10}$ by
period 14. It is the wrong statistic, for two reasons. The smallest of $N$ gaps falls as $L/N^2$, where a
typical gap falls as $L/N$. It measures an extreme value. And it is measured in $A$ alone, a
projection of the section. The pair that sets it at period 7, the orbits 011111 and 0111111, are
$3.6\times10^{-5}$ apart in $A$ but $3.9\times10^{-3}$ apart in the seven variables of the section. The pair at period 14 is $10^{-10}$ apart in $A$ and $10^{-5}$ apart in the full state; they lie on
different sheets. Measured in all seven variables, the closest approach on the section between two
different orbits is $1.1\times10^{-3}$ through period 7, $6.9\times10^{-4}$ through period 8 and
$2.2\times10^{-4}$ through period 9. It reaches $\delta$ between periods 8 and 9.

\subsection{The names}

For an individual orbit the question is different again. Its name is the sequence of sides of the
partition on which its points fall, and the name is in doubt if a point lies within $\delta$ of $A^*$,
where the sheets could put it on either side. This is the mechanism by which a misplaced partition
corrupts the symbolic dynamics \cite{Bollt2001}. If periodic points were spread uniformly, an orbit of
period $n$ would have a point within $\delta$ of $A^*$ with probability about $2n\delta/L$, and among the
184 orbits through period 15 about 14 would have one. None does. The nearest periodic point to $A^*$
through period 15 is $7.0\times10^{-4}$ away ($1.8\,\delta$), on an orbit of period 13; through period
12 the nearest is $3.1\times10^{-3}$, eight thicknesses. The partition line sits in a gap in the set of
periodic points. Kennel and Buhl \cite{KennelBuhl2003} note that unstable periodic orbits avoid the
neighborhood of the homoclinic tangencies, and Plumecoq and Lefranc \cite{PlumecoqLefranc2000a} traced
their one misnamed orbit to a single point very close to the border. The reason is the kneading theory
of unimodal maps \cite{MilnorThurston1988}. A point near the critical point follows the itinerary of the
critical point itself for many iterates, and a periodic orbit can come only as close as its period lets
it follow that itinerary.

Through period 13 the closest approach shrinks by a factor of about 0.74 per period, from
$1.8\times10^{-2}$ through period 2 to $7.0\times10^{-4}$ through period 13, which puts the first
periodic point within $\delta$ of $A^*$ near period 15. The longer orbits test this. The first periodic
points within $\delta$ of $A^*$ appear at period 17, at $0.90\,\delta$ and $0.96\,\delta$. Through period
21 there are eight, the closest $1.7\times10^{-4}$ ($0.44\,\delta$) away on an orbit of period 19, and
through period 26 there are 33, the closest $6.4\times10^{-5}$ ($0.17\,\delta$) away on an orbit of
period 25. Most of them end in 011011111 after a run of 01s, and most come in pairs whose words differ in
one symbol and whose differing points lie on opposite sides of $A^*$, as Grassberger et al.\
\cite{Grassberger1989} describe for saddle-node partners. For these orbits the comparison with $\delta$
says nothing, and the question becomes where the partition really runs. Section~\ref{sec:symbolic}
answered it. The partition through the tangencies lies within $2\times10^{-5}$ of $A^*$ and varies from
sheet to sheet by less than $10^{-5}$. For the names the comparison is between the distance of the
periodic points from the partition, $7.6\times10^{-5}$ at the least, and the distance of the partition
from $A^*$. The names hold through period 26.

\subsection{The embedding}

For linking numbers the two things to be told apart are two curves anywhere along their length, and the
distance is $d_n$, the closest approach in three dimensions between orbits of period at most $n$
(Table~\ref{tab:emb}). I measured it in the principal components, which are in the units of $\delta$;
the delay and differential embeddings may separate the orbits differently, and $d_n$ is a guide and not a
measurement in the embeddings that were tested. It falls faster than the spacing on the branch line,
because whole curves come closer than their section points, and it reaches $\delta$ between periods 7
and 8 ($3.9\times10^{-4}$ through period 7, $2.5\times10^{-4}$ through period 8). That is where the
linking numbers begin to disagree with the template in earnest, ten pairs of 55 at period 7 after one at
period 6, and where the two dynamical embeddings begin to disagree with each other.

\subsection{A misplaced partition}

\begin{figure}[ht]
\centering\includegraphics[width=\linewidth]{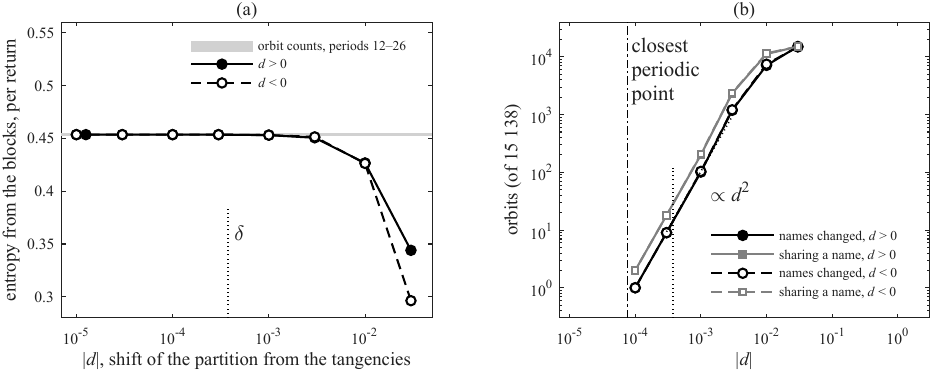}
\caption{A misplaced partition, the line $A = A_t + d$ in place of the tangencies. (a) The entropy of the
symbols of $4\times10^6$ returns, from the slope of the logarithm of the number of distinct blocks of 10
to 22 symbols; the grey band is the range of the slopes of the orbit counts. (b) The number of the
15\,138 orbits through period 26 whose names change, and the number that share a name with another orbit.
The dash-dotted line marks the periodic point closest to the partition, the dotted lines the thickness
$\delta$.}
\label{fig:misplaced}
\end{figure}

Bollt et al.\ \cite{Bollt2000,Bollt2001} asked what a threshold placed away from the generating
partition does to the symbolic dynamics. For the tent map, numerically for the H\'enon map, and in data
from the Belousov--Zhabotinsky reaction they found that it can lower the topological entropy, sometimes
by a great deal, and leave a high degree of non-uniqueness in the coding. Here the generating partition
is known, and the question can be asked of the flow directly. I moved the partition to $A = A_t + d$ and,
for each shift, read the symbols of a new trajectory of $4\times10^6$ returns and renamed all 15\,138
orbits (Fig.~\ref{fig:misplaced}).

The names are the sensitive test. They do not change for $|d| \le 3\times10^{-5}$ on either side, which
includes the line $A = A^*$. At $|d| = 10^{-4}$ one orbit changes its name and takes the name of another,
as it must once the shift passes the closest periodic point, $7.6\times10^{-5}$ away. At
$|d| = 3\times10^{-4}$, about $\delta$, nine orbits change their names and 18 share a name, and at
$|d| = 10^{-3}$ about 100 change and 200 share. Between $3\times10^{-4}$ and $3\times10^{-3}$ the number of
renamed orbits grows roughly as $d^2$, faster than the linear growth a uniform spread of periodic points
would give, which is consistent with the avoidance of the critical point described above.

The entropy is a blunt test. Estimated from the growth of the number of distinct blocks of 10 to 22
symbols, it is 0.4535 at the tangencies, inside the range of the orbit counts, and unchanged to four
figures for every $|d| \le 3\times10^{-4}$. At $|d| = 10^{-3}$, with 200 orbits sharing names, it has
fallen only to 0.4531. It falls by 0.002 to 0.003 at $3\times10^{-3}$, to 0.427 at $10^{-2}$, and to 0.30
and 0.34 at $d = \mp3\times10^{-2}$, nearly a quarter of the length of the attractor. Nor does the
grammar warn; the word 00, which the flow never produces, first appears at $d = +3\times10^{-2}$. In this
flow a misplaced partition destroys the one-to-one coding well before it lowers the entropy. A
threshold that gives the right entropy is not thereby a generating partition. The names of the periodic
orbits can detect a misplaced partition and the entropy of the symbol sequence cannot. The shifts I tried
are too coarse a grid to say whether the entropy is the non-monotone devil's staircase that Bollt et al.\
found for the tent map.

\subsection{What the comparison shows}

A low-dimensional topological model of a higher-dimensional flow is right up to a period, and the period
depends on the question. Here three questions have three answers. The linking numbers of the embedded
orbits hold through period 5 and fail from about period 7, the one-dimensional map supplies distinct
orbits through period 10, and the symbolic names hold through period 26 at least. The first two come from
comparing the one thickness $\delta$, set by the contraction, with a spacing set by the expansion and
measured on the orbits, the closest approach of curves in space and the median spacing of points on the
branch line. For the names the comparison is between the distance of periodic points from the partition
and the distance of the partition from $A^*$, which is about a thirtieth of $\delta$ on average and a twentieth at most. Within its period
a model's predictions can be used. The orbits it predicts exist, the names it assigns are the flow's, and
the linking numbers of its orbits are those of the flow seen through the chosen observable. Beyond it the
predictions are statements about the model, to be tested before they are used. The map reaches further
than the embedding. Which orbits exist and what they are called is best asked of the map, and how they
sit in space is the embedding's question, with a shorter reach. The period-doubling orbits of
Table~\ref{tab:braids} are the skeleton of the attractor at periods 1, 2, 4 and 8, and a description that
resolves to period 10 holds that skeleton; a thicker attractor, with $|\Lambda_2|$ of order one, would
not be resolved past the first few doublings.

Two caveats apply. The thickness $\delta$ is the thickness as the one-dimensional map sees it. A
description that keeps track of the sheets, as the partition of Sect.~\ref{sec:symbolic} does through
the past, sees a much smaller one, which is why the names reach further than $\delta$ alone would allow;
this is the direction of de Carvalho and Hall's pruning theory \cite{deCarvalhoHall2001}. And the rate at
which periodic points approach the critical point is a property of this map. The comparison with
$\delta$ is general; the numbers are not.

\section{Noise}
\label{sec:noise}

\begin{figure}[ht]
\centering\includegraphics[width=\linewidth]{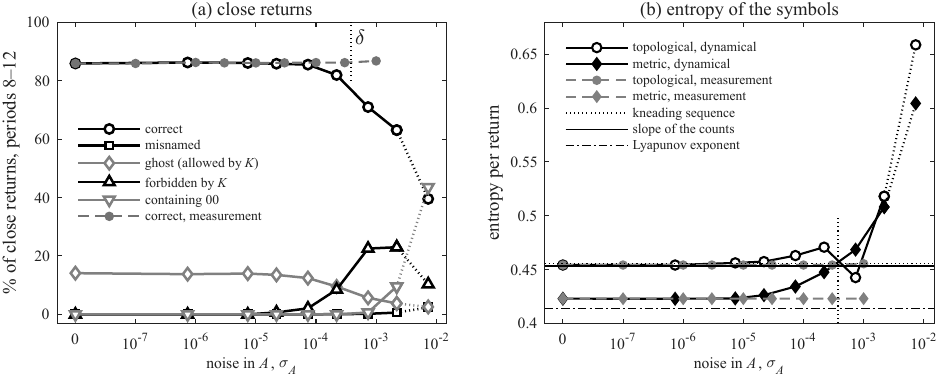}
\caption{Noise. (a) The close returns of periods 8 to 12 of $2\times10^6$ returns with dynamical noise
(open symbols) that shadow an orbit and carry its name (correct) or another (misnamed), and that shadow
no orbit and carry a word the kneading sequence $K$ allows (ghost), one it forbids, or one containing 00;
filled grey circles, correct names with measurement noise. The noise is given by its effect on $A$ after
one return, $\sigma_A$; the clean record is drawn at the left, and the dotted line marks the thickness
$\delta$. Dotted segments end at the last dynamical level, at which 3 per cent of the returns left the attractor. (b) The topological and metric entropies of the symbols from their blocks of 8 to 18, with the slope of the counts, the kneading value and the Lyapunov exponent.}
\label{fig:noise}
\end{figure}

A model is clean and data are not. I therefore asked what noise does to the results above. For dynamical noise I kicked the state on the section by a random vector of size $\sigma$ in each coordinate after every return. For measurement noise I added noise of size $\sigma$ to every point of a clean record. I used values of $\sigma$ from
$10^{-7}$ to $10^{-3}$, with $2\times10^6$ returns at each level. A kick changes $A$ after one return by a
median 7.3 times its size (0.7 to 14.5 times for the middle 80 per cent of points), and I give the
dynamical noise as $\sigma_A = 7.3\,\sigma$, its effect on $A$; for measurement noise
$\sigma_A = \sigma$. From each record I took the close returns of periods 1 to 12, the points to which
the trajectory comes back within $3\times10^{-3}$ after $n$ returns (raised to $3.2\times10^{-3}$ and
$1.1\times10^{-2}$ at the two largest noise levels, to stay above the noise; part of the change in the counts at those levels comes from the threshold). I asked of each whether it
shadows an orbit of the flow, staying within 0.05 of it along the whole stretch, and whether it carries
that orbit's name (Fig.~\ref{fig:noise}). A kick at each return stands in for continuous noise, and the
test uses the full state on the section; data would give one observable.

Even without noise, not every close return shadows an orbit. Seventy per cent of the close returns of
period 9 follow one of the two words, 010110111 and 011011111, that the kneading sequence allows and the
flow lacks. The nearest orbit of period 9 is 0.12 away, nearly the length of the attractor. These
``ghosts'' are 14 per cent of all the close returns of periods 8 to 12, and probably the remains of orbits
the flow has recently lost. A close return in a record is not by itself evidence of an
orbit.

Measurement noise does almost nothing up to $\sigma \approx \delta$. The names, the ghosts and the
entropies are unchanged through $\sigma = 3\times10^{-4}$ and change only slightly at $10^{-3}$.
Dynamical noise acts in three stages. The grammar goes first. At $\sigma_A = 7\times10^{-6}$, a fiftieth
of $\delta$ and about the spread of the tangencies from sheet to sheet, the topological entropy of the
symbol blocks rises from 0.4541 to 0.4561 (the clean value differs from the 0.4535 of Sect.~\ref{sec:reach} only in the block lengths and the length of the record), by about the gap between the flow and its one-dimensional map.
No new names appear among the close returns through period 12 at that level. Blurring the sheets, and
with them the pruning front, would do this, but I have not shown that it is what happens. With noise
every block has some chance of appearing, and the number of distinct blocks also grows with the length of
the record, and for a noisy record this estimate is not a property of the system alone. Next the noise
invents close returns. From $\sigma_A \approx 2\times10^{-5}$ there are close returns that shadow no orbit
and carry names the kneading sequence forbids, 0.7 per cent of those of periods 8 to 12 at
$2\times10^{-5}$, 8.5 per cent at $2\times10^{-4}$ and 23 per cent at $7\times10^{-4}$, with words
containing 00 from $7\times10^{-4}$. The ghosts fade as the noise grows, from 14 per cent to 4. The names
go last. A close return that does shadow an orbit almost never carries the wrong name, 0.1 per cent of
them at $\sigma_A = 2\times10^{-4}$ and 1 per cent at $2\times10^{-3}$, five times $\delta$. That fits
the distance of the periodic points through period 12 from the partition, $3\times10^{-3}$ or more.

The metric entropy of the blocks, 0.423 for the clean flow, starts to rise at
$\sigma_A \approx 2\times10^{-5}$, and between $7\times10^{-5}$ and $2\times10^{-3}$ the rise grows
roughly as $\sigma_A^{1/2}$, a power law of the kind Crutchfield and Packard
\cite{CrutchfieldPackard1983} found for the noisy logistic map. Smooth averages of the dynamics are
expected to change by terms of order $\sigma^2$ \cite{ChaosBook}. The block entropy is not such an
average but a count of symbol sequences, and noise near the partition changes the symbols directly. The
topological entropy from the blocks is not monotone; it dips at $\sigma_A = 7\times10^{-4}$ to 0.442,
between 0.471 and 0.518 at the neighboring levels, even when only blocks seen three times are counted. I
do not understand the dip, and under noise the metric entropy is the safer measure. At
$\sigma = 10^{-3}$ three per cent of the returns had left the attractor, and that level should be set
aside.

A misplaced partition and dynamical noise thus do roughly opposite things, although the two tests differ
(orbits through period 26 against close returns through period 12, and different records). A partition
misplaced by $10^{-3}$ leaves the entropy alone and renames orbits, all of them of period 13 or more.
Dynamical noise a hundred times smaller changes the estimated entropy, and the names of the close returns
that shadow orbits through period 12 survive noise five times $\delta$. For a record, a close return must
be checked before it is taken for an orbit, by whether its name is allowed, by whether the same word
returns, and best by Newton's method in a model. A deterministic orbit is of use to a noisy flow only if
the noise it accumulates in one period, which Cvitanovi\'c and Lippolis \cite{CvitanovicLippolis2012}
estimate from the orbit and its linear stability alone, is smaller than its distance from the partition
and from its neighbors. The list of orbits provides everything that estimate needs, orbit by orbit.

\section{Discussion}
\label{sec:discussion}

\subsection{Where cycle expansions work and where they fail}

For this flow, neither uniformly hyperbolic nor of finite grammar, the cycle expansions give some
quantities easily and one with difficulty. The topological entropy, the escape rate, the mean return time
and the mean wave amplitude converge with the orbits ordered by period, the entropy to 0.0002 and the
smooth averages to a few parts in $10^5$ by period 26. The Lyapunov exponent does not, because the
orbits missing at any finite period are those that pass close to the critical point, where the
stretching is strongly negative. Adding the long, weakly unstable orbits and ordering the expansion by
stability with a smoothed cutoff recovers it to half a per cent. The example shows where the expansion
fails and how to repair it, but not why the convergence is as slow as it is, nor whether the answer is
particular to this flow. Several tests would tell, and the orbits and scripts make each of them a modest
calculation.

The first concerns the grammar. As the friction is varied the kneading sequence changes, and at
parameters where it is preperiodic the one-dimensional map has a finite Markov partition and a rational
topological zeta function \cite{MilnorThurston1988}, although the flow's own pruning front need not be
finite there. Repeating the expansions at a few such parameters, and at generic ones nearby, would
separate the effect of the grammar from that of the critical point; if the critical point is the cause,
the Lyapunov exponent should converge slowly in both. The second concerns hyperbolicity. The error at
truncation $N$ should be set by the measure the weakly unstable orbits carry beyond $N$. The growth rate
of the least unstable orbits, 0.23 to 0.30 per return here, and the weight of the orbits beyond the
cutoff can both be measured, and a quantitative relation between them and the error of the Lyapunov
exponent would turn the account of Sect.~\ref{sec:cycle} into a prediction. The third concerns the
observables. The smooth averages and the Lyapunov exponent are two ends of a scale, how strongly an
observable weights the neighborhood of the critical point. Indicator functions of small windows about
$A^*$ and its images, and powers of the stretching, fill in the scale.

The fourth concerns the remedies. The theory offers inducing and resummation for marginal fixed points
\cite{ChaosBook}, and only stability ordering with smoothing has been tried here. A quadratic critical
point is not a marginal fixed point, and whether an induced map that treats the passages near $A^*$
separately speeds the convergence is an open question. The fifth is a comparison. The same diagnostics
applied to the logistic and H\'enon maps, at parameters with about the same entropy, would separate what
is generic to a folding map from what belongs to this flow, with its weak contraction, its second
contracting direction and its non-monotone pruning front. The last concerns noise. A small amount of
noise smooths the singularities of the natural measure on the critical orbit and blurs the pruning front.
Whether the cycle expansion of a noisy flow converges faster than that of the deterministic one, and at
what cost in accuracy, would say whether noise helps the theory as well as limiting it.

\subsection{Records and higher dimensions}

Topological methods are useful mainly as a way of comparing a model with data. Two models, or a model and
a record, can agree in their spectra and still differ in which orbits exist, what they are called and how
they wind about one another. A stretch of record that follows a given orbit of period $n$ turns up about
$N e^{-\lambda n}$ times in $N$ returns. With $N \approx 100$ and $\lambda \approx 0.4$, an orbit of period
five or six is followed about ten times and one of period ten once or twice. A short record shows the
skeleton of low period, which is also where the template is most reliable. The noise study of
Sect.~\ref{sec:noise} adds that a close return must be checked before it is used, and that the grammar is
the first casualty of dynamical noise. These numbers matter for geophysical records. The instrumental record of El Ni\~no gives about a hundred returns of the annual map, and J.~Mindlin and coworkers have reported, in a conference abstract \cite{Mindlin2024}, unstable periodic orbits of whole-year period in it and in two climate models. The seasonally forced delayed-oscillator model
of El Ni\~no \cite{Tziperman1994}, whose chaotic set is far thinner than the one here, is the subject of a separate study \cite{Tufillaro2026b}. Samelson and Tziperman \cite{SamelsonTziperman2001} studied the
instability of a chaotic El Ni\~no model in a related spirit.

Two directions lead beyond three dimensions. Linking numbers lose their meaning for closed curves in more
than three dimensions, but the existence of periodic orbits, the symbolic dynamics and a lower bound on
the topological entropy do not. These could in principle be established in the full phase space by interval arithmetic. An interval Newton method on the multiple-shooting equations proves that an orbit exists \cite{Galias2001}, and covering relations between boxes with one expanding and six contracting
directions prove the symbolic dynamics and bound the entropy \cite{ZgliczynskiGidea2004,Day2008}, given a rigorous integrator \cite{Kapela2021}. For an eight-dimensional flow with multipliers as disparate as
these that would be a real test of the methods. The second direction is the partition when the attractor
stretches in two directions. Here the section has one expanding direction, and the boundary is fixed by one
number on each sheet and the past of a point says which sheet it is on. With two expanding directions the
partition has to be assembled from curves of tangency. Davidchack et al.\ \cite{Davidchack2000} build
partitions from periodic orbits and demonstrated the method on the H\'enon and Ikeda maps. Chai and Lan
\cite{ChaiLan2021} treat a three-dimensional map with one expanding direction, and Li et al.\
\cite{Li2025} report a partition for a hyperchaotic map without testing it against periodic orbits. A flow
with two expanding directions, with its orbits found and named as here, would supply that test. The templex \cite{Charo2022}, a cell complex with a directed graph that does the work of a template, is not limited to branched two-manifolds and has been applied to an attractor in four dimensions \cite{Mosto2024}; its noise-driven form \cite{Charo2021,Charo2023} describes how the topology of a random attractor changes.

\subsection{Summary}

In summary, I have shown that the periodic-orbit program can be carried through, and checked at every
step, on an eight-dimensional geophysical flow whose return map is nearly one-dimensional. The 15\,138 prime orbits found through period 26, which appear to be all there are, are correctly named by the partition through the homoclinic tangencies. The grammar of the one-dimensional map fails from period 9, and the topological zeta function
of the orbits shows that no unimodal map has them and no others. The cycle expansions give the entropy, the escape rate
and the smooth averages with the orbits ordered by period, and give the Lyapunov exponent only once the
long, weakly unstable orbits near the fold are included and the expansion is ordered by stability. The
thickness of the attractor, compared with spacings measured on the orbits, says how far the template,
the one-dimensional map and the symbolic names each reach. I hope that the orbits and scripts, which are
available with this paper, make the model a useful test case for the questions of
Sect.~\ref{sec:discussion}.

\section*{Acknowledgments}

It is a pleasure to thank Roger Samelson, whose papers on this model started this study. I used Claude (Anthropic) to document and check the MATLAB code, assist with
the figures and edit the text for clarity. I reviewed and validated all AI-assisted output and take full
responsibility for the content of this paper.

\appendix
\section*{Appendix: Code and data}
\addcontentsline{toc}{section}{Appendix: Code and data}

The calculations are MATLAB scripts, each saving what the next one reads, with the return map and its
Jacobian also in C (called from MATLAB), which agrees with the MATLAB version to $10^{-12}$ and is about
30 times faster. They run in minutes on a desktop computer with 16 workers. The scripts, the list of
orbits with their periods, multipliers and section points, and the weakly unstable orbits of periods 27
to 43 are archived on Zenodo, \href{https://doi.org/10.5281/zenodo.24952172}{doi:10.5281/zenodo.24952172}.

\begin{itemize}\setlength{\itemsep}{1pt}
\item \texttt{sam01\_attractor}: the model, a ramp in $\gamma$ from 0.1280 to 0.1315 that lands on
  Samelson's attractor, 25\,000 returns to the section, the binned one-dimensional return map, and $p_1$.
\item \texttt{sam02\_orbits}: the admissible words through period 15, inverse iteration on the map, the
  lift to the section, and multiple-shooting Newton with the exact Jacobians.
\item \texttt{sam03\_linking}: orbits re-integrated at $\Delta t = 0.01$; linking numbers as signed
  crossings in six embeddings, with the Gauss integral as a check; the four two-branch templates.
\item \texttt{sam06\_braids}, \texttt{sam11\_entropy}: braids of orbits, pairs and triples, classified with
  braidlab; interval and braid forcing entropies through period 20.
\item \texttt{sam07\_resolution}: the thickness, the spacings and the distances from $A^*$.
\item \texttt{sam08\_census}, \texttt{sam10\_front}: starting points from a trajectory of $4\times10^6$
  returns, multiple shooting through period 26, the kneading sequence, the pruning front and the test of
  every word against both.
\item \texttt{sam09\_partition}, \texttt{sam14\_symbolplane}: the homoclinic tangencies for each past, and
  the symbol plane.
\item \texttt{sam12\_misplaced}, \texttt{sam13\_noise}: the misplaced partition and the noise study.
\item \texttt{sam15\_zeta}: the topological and dynamical zeta functions, the cycle averages and the
  trajectory values.
\item \texttt{ce01\_measures} to \texttt{ce04\_weak}: the multiplier check, the spectral determinant,
  stability ordering, the measure from the orbits, the critical orbit, the shape of the pruning front, and
  the search by stability with the smoothed cutoff.
\item \texttt{po\_export}, \texttt{po\_figs}: the orbit tables of the archive, and Figs.~\ref{fig:attractor}, \ref{fig:census}, \ref{fig:linked}, \ref{fig:entropy}, \ref{fig:where}, \ref{fig:misplaced} and \ref{fig:noise} from the saved results.
\end{itemize}

The cycle expansion of Sect.~\ref{sec:cycle} is one recursion over the orbits sorted by period. With
\texttt{deg} the periods $n_p$, \texttt{w} the weights $1/|\Lambda_p|$ and \texttt{obs} the orbit sums
$A_p$ of the observables (one row each),
\begin{verbatim}
c = [1 zeros(1,K)];  D = zeros(size(obs,1), K+1);
[~, o] = sort(deg);
for q = o(:)'
  k = deg(q);  if k > K, continue, end
  sh = [zeros(1,k) c(1:K+1-k)];
  D  = D - w(q)*[zeros(size(D,1),k) D(:,1:K+1-k)] - w(q)*obs(:,q)*sh;
  c  = c - w(q)*sh;
end
\end{verbatim}
leaves in \texttt{c} the coefficients of $1/\zeta$ through $z^K$ and in \texttt{D} the coefficients of
$\partial(1/\zeta)/\partial\beta$ for each observable. Truncating at $N \le K$, the escape rate is
$\ln z_0$ for the smallest positive zero $z_0$ of $\sum_{i \le N} c_i z^i$, and $\langle a \rangle$ is the
ratio of the sums of the corresponding rows of \texttt{D}, the row for the observable $n_p$ supplying
$\langle n\rangle_\zeta$. Setting \texttt{w} to 1 gives the topological zeta function.

\small
\bibliographystyle{unsrtnat}
\bibliography{baroclinic_po}

\end{document}